\pdfoutput=1
\documentclass[preprint]{iacrtrans}

\usepackage{booktabs}
\usepackage{multirow}
\usepackage{graphicx}
\usepackage{xcolor}
\usepackage{tikz}
\usetikzlibrary{arrows.meta,positioning,fit,calc}

\author{Jieyu Zheng}
\institute{Open Security Research (OSR), Shenzhen, China\\
  \email{jieyu.zheng@osr-tech.com}}
\title{LPMGen: Generating Vectorized NTT-Based Polynomial Multipliers for Lattice Cryptography}

\usepackage{hyperref}
\usepackage{hyperxmp}
\hypersetup{keeppdfinfo=true}
\begin{document}
\keywords[Polynomial multiplication, Number-theoretic transform, SIMD, Code generation]{Polynomial multiplication \and Number-theoretic transform \and
  SIMD \and Code~generation}
\makeatletter
\hypersetup{pdftitle={\@title},pdfauthor={\@author},
  pdfsubject={NTT-based polynomial multiplication for lattice cryptography},
  pdfkeywords={\@IACR@PDFkeywords}}
\makeatother
\maketitle

\begin{abstract}
Building efficient vectorized implementations of NTT-based polynomial
multiplication in lattice-based cryptography still demands extensive
manual optimization whenever the polynomial ring or target vector
architecture changes. We present LPMGen, an automatic code generator
targeting AVX2 and AVX-512 with both C and Jasmin backends. It jointly
optimizes coefficient layouts and modular reductions across the forward
NTT, multiplication in the NTT domain, and inverse NTT, pairing a cost
model that shortlists schedules with an autotuner that selects compiled
kernels on the target processor. We evaluate complete AVX2 products
across 23 distinct dimension--modulus pairs on an Intel Xeon
Platinum~8380 processor. In this setting, the generated C code reduces
cycle counts compared with \texttt{pq-crystals} assembly by 6.9\% for
ML-KEM and 5.6\% for ML-DSA; on AVX2, the Jasmin backend uses 9.5\%
fewer cycles than \texttt{libjade} for ML-KEM and 20.4\% fewer than
\texttt{formosa-mldsa} for ML-DSA. Under Anthropic's FastPQ interfaces,
the generated forward transforms lower cycle counts by 10.1\%--19.1\%
on AVX2. Against three
NGCC submissions with matched product interfaces and AVX2 forward
and inverse NTTs, LPMGen uses 17.1\%--42.0\% fewer cycles. For the
KpqC parameter set HAETAE-2, it uses 1.5\% fewer cycles per product
than a baseline built from SUPERCOP's AVX2 kernels.
For Saber on AVX2 with Clang, LPMGen uses 27.7\% fewer cycles than
Toom--Cook and 7.1\% fewer than the multi-modulus NTT, whereas with GCC it stays
within 1\% of Toom--Cook and requires 8.2\% more cycles than the
multi-modulus NTT.
\end{abstract}
\titlerunning{LPMGen}

% sections/01-introduction.tex
\section{Introduction}
\label{sec:intro}

A large-scale quantum computer would break much of the public-key
cryptography in use today~\cite{shor1997}. Three of the four algorithms
NIST selected at the end of its third round of post-quantum
standardization are lattice-based~\cite{nistir8413}. Two of them,
ML-KEM and ML-DSA, are now federal standards~\cite{fips203,fips204}.
Other standardization efforts show the same trend. South Korea's KpqC
competition includes the lattice schemes HAETAE and
NTRU+~\cite{kpqc,haetae}. In the first round of China's Next-generation
Commercial Cryptographic Algorithms program (NGCC)~\cite{ngccround1},
$43$ of the $84$ public-key candidates were lattice-based.
Saarinen~\cite[Table~1]{saarinen2026ngcc} counts $11$ lattice-based
signatures out of $34$, $25$ key encapsulation mechanisms out of $41$,
and $7$ key exchange protocols out of $9$.
Much of the cost of these schemes lies in multiplying polynomials.
For rings such as $\mathbb{Z}_q[X]/(X^n+1)$, a common way to accelerate
this multiplication is the number-theoretic transform (NTT).

Experienced cryptographic engineers write highly optimized NTTs by
hand, one scheme and one instruction set at a time. The CRYSTALS team provides hand-written AVX2 assembly
implementations of the NTTs used in ML-KEM and
ML-DSA~\cite{kyberavx2source,dilithiumavx2source}.
Several subsequent works extend these optimizations to AVX-512~\cite{zheng2023dilithiumavx,dilithiumavx512}.
Writing such a kernel means deciding how to place coefficients in
vector registers, which butterfly levels to group so that data stays
in registers, when to permute coefficients between lanes, and where
to reduce them so that no intermediate value overflows its lane.
The techniques behind these decisions, such as signed Montgomery
multiplication and delayed Barrett reduction~\cite{seiler2018}, carry
over from one implementation to the next. The decisions themselves
depend on the ring and the instruction set.

For designers exploring new lattice parameter sets, hand-tuning a
multiplier for each candidate ring makes performance comparisons costly.
Even changing only the dimension $n$ can change the arithmetic.
ML-KEM and the NGCC submission BW-KEM C512 both
use $q=3329$, which allows seven levels of the negacyclic NTT. These
levels leave quadratic factors at $n=256$ and degree-four factors at
$n=512$, so changing the dimension also changes the multiplication in
the transform domain.

Our goal is to help designers of lattice-based cryptographic schemes
compare candidate rings before committing to a parameter set. Given a
ring $\mathbb{Z}_q[X]/(X^n+1)$ and a target instruction set, we aim to
generate a complete vectorized polynomial multiplier that is competitive
with hand-optimized implementations. We want designers to be able to
vary $n$ and $q$ while retaining confidence that intermediate values fit
their SIMD lanes, that the multiplier computes the intended ring product,
and that its control flow and memory accesses are independent of secret
coefficients.

How much of this work can we automate? A generator can implement
the shared arithmetic techniques once and derive the butterfly
operations and their constants from the ring parameters. The least
constrained part of the implementation is data movement. The NTT
specifies which coefficients must meet at each level, but leaves us
free to choose when to move them between lanes and in which order
to leave them for the next operation.

Consider the last level of the ML-KEM forward NTT. It leaves 128
pairs of coefficients, one for each quadratic factor of $X^{256}+1$.
Placing the two coefficients of a pair in adjacent lanes can save
a permutation in the forward transform. The multiplication that
follows then needs shuffles to form the cross terms. If we leave
the coefficients in corresponding lanes of two registers, the
multiplication can proceed lane by lane. A similar choice arises
when we omit a modular reduction. How much we can save depends on
the range of values the next kernel can accept.

Some NTT generators fix the layout through the decomposition they
use~\cite{masuda2024ntt,tokuda2023polymul}. Others take a permutation
schedule from the programmer~\cite{pqsrcnttcompiler}. Recent work
compiles complete ML-KEM and ML-DSA pipelines~\cite{hung2026pqcmlir}
or specializes kernels for particular interfaces, as in Anthropic's
FastPQ~\cite{fastpq}. Given a polynomial ring, an instruction set
and a caller's interface, can we derive permutation schedules that
let the forward NTT, leaf product and inverse use compatible layouts
and coefficient ranges?

\paragraph{Contributions.}
In this work, we present \textbf{LPMGen} (Lattice-Based Polynomial
Multiplication Generator), which automatically generates vectorized
implementations of polynomial multiplication in
$\mathbb{Z}_q[X]/(X^n+1)$ for a given $n$, $q$, and target
instruction set.
\begin{itemize}
  \item \emph{A model of data movement in a SIMD NTT and a search over it.}
  We describe a layout by the placement of coefficient index bits,
  specify when a butterfly level is legal in that layout, and use bit
  exchanges to move between layouts. For a complete product, the
  search can choose the layout left for the leaf multiplication.
  When a caller prescribes the output order, we search backwards
  for input permutations that let us fold one or two butterfly levels
  into the preparation of small inputs
  (\S\ref{sec:perm}, \S\ref{sec:backward}).

  \item \emph{Generating the complete product.}
  We derive the twiddle tables from the ring parameters and use integer
  range analysis to place the reductions required by each schedule.
  We generate the forward NTT, leaf product and inverse
  with matching layouts and ranges so that \texttt{poly\_mul} returns
  canonical coefficients in natural order. For moduli that lack
  suitable roots, LPMGen selects auxiliary primes and uses the Chinese
  remainder theorem (CRT) to reconstruct the product
  (\S\ref{sec:lazy}, \S\ref{sec:product}, \S\ref{sec:crt}).

  \item \emph{Selection by measurement.}
  Cost models narrow the search to a shortlist. The autotuner
  times complete products on the target processor. It varies both
  the layout and the number of vectors kept together across butterfly
  levels (\S\ref{sec:cost}).
\end{itemize}

\paragraph{Results.}
Across the lattice schemes we benchmarked on AVX2, LPMGen generally
produced polynomial multipliers competitive with implementations
hand-tuned by cryptographic engineers.

LPMGen's AVX2 multipliers passed differential tests for all $23$
dimension--modulus pairs, including ten from seven NGCC submissions.
For a single complete product, the generated C code used $6.9\%$
fewer cycles than \texttt{pq-crystals} AVX2 assembly for ML-KEM and $5.6\%$
fewer for ML-DSA. The AVX2 Jasmin kernels saved $9.5\%$ against
\texttt{libjade} for ML-KEM and $20.4\%$ against \texttt{formosa-mldsa}
for ML-DSA (\S\ref{sec:eval-compare}).

At Anthropic's FastPQ~\cite{fastpq} interfaces, LPMGen saved $10.1\%$ to
$19.1\%$ on AVX2 (\autoref{tab:replay-small}).

For HAETAE-2 (KpqC), LPMGen saved $1.5\%$ per product against a multiplier
built from SUPERCOP's AVX2 routines (\S\ref{sec:eval-breadth}).
Against three NGCC submissions with matched product interfaces and AVX2
forward and inverse NTTs, LPMGen saved $17.1\%$--$42.0\%$. Of the three
original AVX2 pipelines tested, only BiT-128 used fewer cycles than
LPMGen (\S\ref{sec:eval-ngcc}).
For Saber, LPMGen used fewer cycles than both Toom--Cook and the
multi-modulus NTT with Clang. With GCC, it was close to Toom--Cook
and slower than the multi-modulus NTT (\S\ref{sec:saber-comparison}).

% sections/01b-related.tex
\section{Related Work}
\label{sec:related}

We use ML-KEM and ML-DSA to identify the corresponding polynomial
arithmetic throughout, including in work that predates standardization.

\paragraph{NTT generators.}
Masuda and Kameyama synthesize AVX2 and AVX-512 NTTs via a typed
tagless-final interface~\cite{masuda2024ntt}. Tokuda and Kameyama use
interval analysis during code generation to elide redundant reductions, extending
support to the inverse NTT and complete polynomial
multiplication~\cite{tokuda2023polymul}. In both systems, however, the
decomposition strategy fixes the coefficient layout. By contrast, even for a
fixed leaf degree, LPMGen searches over alternative ways to distribute leaf
coefficients across SIMD registers and propagates the chosen layout through
the forward NTT, leaf product, and inverse NTT.

Xu et al.~\cite{plantardcodegen} propose an NTT code generator for
ML-KEM, ML-DSA, and Falcon. Given a parameter triple, their generator
produces NTT implementations in portable C and Jasmin and determines
where to perform modular reductions through static bound analysis.

The PQSRC NTT compiler~\cite{pqsrcnttcompiler} requires the programmer
to specify each butterfly operation, modular reduction, and bit
permutation. It generates vectorized C code using 16-bit arithmetic.

NTTX~\cite{nttx2023} explores different NTT decompositions and
selects the most efficient one through benchmarking on a long-vector
accelerator for fully homomorphic encryption (FHE). The accelerator
supports 128-bit coefficients and hardware modular arithmetic.
Van der Hoeven and Lecerf~\cite{hoeven2026ntt} generate SIMD
NTT codelets for transform lengths of the form $2^i3^j$.

\paragraph{Compiling ML-KEM and ML-DSA.}
The \texttt{pqc-mlir} compiler of Hung et al.~\cite{hung2026pqcmlir} lowers
ML-KEM and ML-DSA to RVV, AVX2, AVX-512, and NEON by fusing up to three
outer NTT layers, aligning inner butterflies with shuffles, and delaying
reductions via per-layer magnitude bounds. LPMGen instead searches across
inter-layer layouts and carries the forward output order into the leaf
product and inverse, preserving a uniform multiplier interface as the ring
and leaf degree vary.

\paragraph{LLM-assisted optimization.}
In LLM-Vectorizer, Taneja et al.~\cite{taneja2025llmvectorizer} use test
feedback to guide large language models (LLMs) in vectorizing scalar
loops. Becker et al.~\cite{becker2026bytes} asked Claude to write
ML-KEM directly in assembly as a single program. The resulting
code batches Keccak permutations across function boundaries.

Anthropic's FastPQ~\cite{fastpq}, developed by Claude, specializes SIMD
layouts for ML-KEM and ML-DSA and selects instruction orderings by
timing them on the target core. We adopt FastPQ's two small-input forward NTT interfaces
and search backwards from each prescribed output order to determine
how to arrange the inputs (\S\ref{sec:backward}). For example, FastPQ's
AVX-512 kernel for ML-KEM with $\eta=2$ uses byte lookups to fold the
first butterfly level into sampling. LPMGen extends this technique to
two levels using only three distinct twiddle multipliers. We compare
the generated kernels with FastPQ in \S\ref{sec:sampled}.

\paragraph{Hand-optimized implementations.}
Seiler's AVX2 techniques underpin the \texttt{pq-crystals} ML-KEM and
ML-DSA kernels~\cite{seiler2018,kyber,ntt_dilithium}. Other AVX2
implementations cover NTRU variants~\cite{lyubashevsky2019nttru}
and multiplication in the NTT-unfriendly rings of Saber and
NTRU~\cite{chung2021nttunfriendly}.
While prior work already uses auxiliary moduli for
Saber~\cite{chung2021nttunfriendly}, LPMGen automates prime-set selection
and jointly synthesizes the input conversions, child multipliers, and
reconstruction.

Formosa-Crypto's Jasmin implementations include AVX2 kernels for
Kyber~\cite{libjade} and ML-DSA~\cite{formosamldsa}.
AVX-512 implementations of ML-KEM~\cite{zheng2024mlkemavx512} and
ML-DSA~\cite{zheng2023dilithiumavx,dilithiumavx512} use hand-tuned
kernels. Similar optimizations target
Falcon~\cite{rubin2026falconavx512,zhang2026falconsign} and other
ideal-lattice schemes~\cite{lei2023avx512}. Parallel efforts target Arm
NEON~\cite{neonntt,nguyen2021neon,nguyen2023falconneon}, Arm's M-profile
Vector Extension~\cite{becker2022mve}, and the RISC-V Vector
Extension~\cite{zhang2025rvv}. Even within one scheme, implementations often
diverge across parameter sets and ISAs---for example, parameter-specific
ML-DSA NTTs~\cite{shi2026dilithium} and the per-ISA backends of
\texttt{mlkem-native}~\cite{mlkemnative} (see Hwang's
survey~\cite{hwangsurvey}).

\paragraph{SIMD permutations.}
SPIRAL synthesizes short SIMD instruction sequences for a given
permutation~\cite{spiral,mcfarlin2011simd}, and related work similarly
decomposes fixed permutations into native
instructions~\cite{kudriavtsev2005permutations,ren2006permutations,gentt},
while general-purpose vectorizers search over packings and layout
rewrites~\cite{goslp,vegen,diospyros}. In a direct product, LPMGen operates
one level higher by choosing the permutations themselves---deciding when to
exchange index bits subject to radix-2 butterfly pairing constraints. The
backward search in \S\ref{sec:backward} further admits unpack-induced
rotations under a fixed output layout and move budget.

\paragraph{Cost models and autotuning.}
ATLAS~\cite{whaley2001atlas} pioneered the empirical selection of
generated code, while FFTW and SPIRAL applied program generation to
linear transforms~\cite{fftwcompiler,fftw3,spiral}. Analytical models
alone have proved effective for dense linear
algebra~\cite{yotov2005search} and polynomial hashing~\cite{sphgen2026}.
For SIMD NTTs, however, the interaction between register allocation
and instruction scheduling~\cite{unison} complicates performance
prediction. In addition, instruction counts and port usage alone do
not fully capture the behavior of modern x86
processors~\cite{uica}. Our static models therefore cannot reliably
distinguish between schedules with similar predicted costs. We use
these models to prune the search space and use the autotuner to benchmark the
remaining candidates for direct multiplication on the target
processor~(\S\ref{sec:cost}). Low-level optimizers such as
SLOTHY~\cite{slothy}, CryptOpt~\cite{cryptopt}, and
Minotaur~\cite{minotaur} operate below the level of SIMD layout
selection and are complementary to LPMGen.

% sections/02-background.tex
\section{Background}
\label{sec:background}

We use the following notation for negacyclic multiplication and the
SIMD operations that implement it. For a broader treatment of polynomial
multiplication in lattice cryptography, see~\cite{hwangsurvey,seiler2018}.

\subsection{The negacyclic NTT}

Let $n$ be a power of two and let $R_q=\mathbb{Z}_q[X]/(X^n+1)$,
where $q>1$. In this subsection, $q$ is an odd prime. We factor
$X^n+1$ over $\mathbb{Z}_q$ while keeping $q$ fixed.
Section~\ref{sec:crt} considers a separate choice, that of computing
the product modulo several primes.

Suppose $2n\mid q-1$. This is precisely the condition under which
$\mathbb{Z}_q$ contains a primitive $2n$-th root of unity $\psi$.
Then $\psi^{2n}=1$, $\psi^k\ne 1$ for $0<k<2n$, and $\psi^n=-1$.
Writing $\omega=\psi^2$, the negacyclic NTT evaluates
$a(X)=\sum_{j=0}^{n-1} a_j X^j$ at the odd powers of $\psi$,
\begin{equation}
  \widehat a_k=\sum_{j=0}^{n-1}a_j\,\psi^{j}\,\omega^{jk}\bmod q,\qquad 0\le k<n,
  \label{eq:ntt}
\end{equation}
so $\widehat a_k$ is the residue of $a$ modulo $X-\psi^{2k+1}$.
We can therefore multiply in $R_q$ by transforming both operands,
multiplying the $n$ corresponding values, and applying the inverse
transform with inverse roots and a factor of $n^{-1}$.

A radix-2 implementation evaluates \autoref{eq:ntt} in $\log_2 n$
levels. Each butterfly combines two coefficients $u,v$ with a twiddle
factor $\tau$ determined by the level and the position within it.
We use Cooley--Tukey (CT) butterflies in the forward NTT and
Gentleman--Sande (GS) butterflies in the inverse NTT,
\begin{equation}
  \operatorname{CT}_\tau(u,v)=(u+\tau v,\;u-\tau v),\qquad
  \operatorname{GS}_\tau(u,v)=(u+v,\;\tau(u-v)),
  \label{eq:butterflies}
\end{equation}
where the inverse uses the corresponding inverse twiddles.
We call the transform \emph{complete} when all $\log_2 n$ levels
are performed. If the required primitive root is unavailable, we can
stop earlier, at factors $X^d-\zeta$ of degree $d>1$. After this
\emph{incomplete} NTT~\cite{hwangsurvey}, we multiply in the
\emph{leaf rings} $\mathbb{Z}_q[X]/(X^d-\zeta)$
(\S\ref{sec:product}).

For example, at $n=256$, the ML-DSA modulus $q=8380417$ admits
all eight levels. In ML-KEM, $q=3329$ and $q-1=13\cdot2^8$. The largest
power-of-two order of a root of unity is thus $256$, so we can perform
seven levels. Each of the $128$ remaining products has two coefficients
per operand and uses the $\zeta$ of its own quadratic factor.

\subsection{Modular arithmetic}

In implementations of ML-KEM, the latency of a division instruction
can depend on secret inputs~\cite{kyberslash}. Our direct kernels implement
Montgomery and Barrett reduction with fixed sequences of multiplications,
additions, and shifts~\cite{montgomery1985,barrett1986,seiler2018}.

\paragraph{Montgomery multiplication.}
For a lane width of $w$ bits, let $R=2^w$ and $q'=q^{-1}\bmod R$.
We store a twiddle $z$ as $\tilde z=zR\bmod q$. To multiply $v$ by
$z$, we set $T=v\tilde z$ and compute
\begin{equation}
  m=T\,q'\bmod R,\qquad \operatorname{REDC}(T)=\frac{T-mq}{R}\equiv TR^{-1}\pmod q,
  \label{eq:redc}
\end{equation}
where we take the signed representative $m\in[-R/2,R/2)$.
Since $T=v\tilde z$, the result is congruent to $vz$ modulo $q$.

For $16$-bit lanes, we precompute $\tilde z q'\bmod R$ and obtain
$m$ from the low half of $v(\tilde z q')$~\cite{seiler2018}. The low
halves of $v\tilde z$ and $mq$ agree, so subtracting the signed high
halves gives the exact quotient in \autoref{eq:redc}. This takes one
low-half multiplication, two high-half multiplications, and a subtraction.

\paragraph{Barrett reduction.}
We use Barrett reduction to bring coefficients back into range after
several butterfly levels. Multiplying $x$ by a precomputed approximation
to $2^s/q$ and scaling by $2^{-s}$ gives an estimate $t$ of $x/q$.
We return $r=x-tq$. The next operation often accepts a wider interval
than $[0,q)$, so we need only bound $r$ for the allowed inputs $x$.
Section~\ref{sec:lazy} derives these bounds.

\subsection{Vector instruction sets}
\label{sec:isa}

We write $\nu$ for the number of coefficients in a vector register.
Both AVX2 and AVX-512 operate lane by lane, but the instructions
needed to bring butterfly partners into corresponding lanes differ
(\autoref{tab:isa}).

\begin{table}[t]
  \centering\small
  \setlength{\tabcolsep}{4pt}
  \caption{SIMD instructions and register sizes used by LPMGen on x86-64.
  The lane count $\nu$ depends on the coefficient width.}
  \label{tab:isa}
  \begin{tabular}{@{}lcc@{}}
    \toprule
    & AVX2 & AVX-512 (F, BW) \\
    \midrule
    vector registers & $16\times 256$ bits & $32\times 512$ bits \\
    $\nu$ at $16$ / $32$ bits & $16$ / $8$ & $32$ / $16$ \\
    $16$-bit products & \texttt{vpmullw}, \texttt{vpmulhw} & \texttt{vpmullw}, \texttt{vpmulhw} \\
    $32$-bit products & \texttt{vpmuldq}, \texttt{vpmulld} & \texttt{vpmuldq}, \texttt{vpmulld} \\
    lane exchanges & \texttt{vperm2i128}, \texttt{vpunpck*}, blends & \texttt{vpermt2w}, \texttt{vpermt2d} \\
    blend control used & immediate & mask register \\
    \bottomrule
  \end{tabular}
\end{table}

For $16$-bit coefficients, AVX2 provides the low- and signed high-half
multiplications used in \autoref{eq:redc}. For $32$-bit coefficients,
\texttt{vpmuldq} computes full $64$-bit products only for even-indexed
lanes, so we move the odd-indexed inputs into even lanes for a
separate multiplication and blend the results. The position of a
lane bit also determines how we exchange it with a register bit.
Unpack instructions operate within each $128$-bit half of a register,
whereas \texttt{vperm2i128} can exchange the halves.

With $32$ registers of $512$ bits, AVX-512 can hold all $256$
coefficients of an ML-KEM or ML-DSA polynomial at either lane width.
As on AVX2, \texttt{vpmuldq} multiplies even-indexed lanes. LPMGen
uses constant masks from the eight mask registers to blend the even
and odd results. For exchanges between registers, \texttt{vpermt2w}
and \texttt{vpermt2d} use an index vector to select each destination
lane from either of two sources. Two such instructions, one per
output register, exchange any lane bit with a register bit without
a mask. The specialized ML-KEM sampler also uses AVX-512 VBMI for
byte permutations (\S\ref{sec:backward}).

% sections/03-overview.tex
\section{Generator Overview}
\label{sec:overview}

\begin{figure}[t]
\centering
\begin{tikzpicture}[font=\small, node distance=4mm,
  box/.style={draw=black!75,rounded corners=2pt,inner sep=5pt,
    line width=.55pt,align=left,font=\small},
  wide/.style={box,text width=.93\linewidth},
  branch/.style={box,text width=.43\linewidth,anchor=north,
    align=flush left},
  flowarrow/.style={-{Latex[length=2mm]},semithick}]
\node[wide] (front) {\textbf{Front end.}
  Given $(n,q,\mathrm{ISA})$, find the root of unity and determine
  the transform depth, leaf degree and lane width.};
\node[wide,below=of front] (search) {\textbf{Search for legal schedules}
  (\S\ref{sec:perm}). Place bit exchanges so that butterfly partners
  occupy matching lanes in separate vectors.};
\node[branch,anchor=north west,minimum height=15mm,fill=black!5] (static)
  at ([yshift=-5mm]search.south west)
  {\textbf{Static selection} (\S\ref{sec:cost})\\
   Use the cost model to select one schedule at the default resident budget.};
\node[branch,anchor=north east,minimum height=15mm,fill=black!5] (tune)
  at ([yshift=-5mm]search.south east)
  {\textbf{Autotuning} (\S\ref{sec:cost})\\
   Shortlist schedules and vary the resident budget for each.};
\node[branch,below=of tune] (candidates)
  {\textbf{For each candidate}\\
   Check ranges, place reductions and generate code for the full product.};
\node[branch,below=of candidates] (best)
  {\textbf{Measure on the target CPU}\\
   Compile each candidate, check its product and time \texttt{poly\_mul}.
   Keep the fastest correct multiplier.};
\node[branch,anchor=west] (generate)
  at (static.west |- {$(candidates.north)!0.5!(best.south)$})
  {\textbf{For the selected schedule}\\
   Check ranges, place reductions and generate code for the full product.};
\node[wide,anchor=north east] (output)
  at ([yshift=-5mm]best.south east)
  {\textbf{Complete multiplier} (\S\ref{sec:product}).
   The public function \texttt{poly\_mul} combines two forward NTTs, the leaf
   product and the matching inverse NTT.};
\draw[flowarrow] (front)--(search);
\draw[flowarrow] (search.south -| static.north)--(static.north);
\draw[flowarrow] (search.south -| tune.north)--(tune.north);
\draw[flowarrow] (static)--(generate);
\draw[flowarrow] (tune)--(candidates);
\draw[flowarrow] (candidates)--(best);
\draw[flowarrow] (generate.south)--(generate.south |- output.north);
\draw[flowarrow] (best.south)--(best.south |- output.north);
\end{tikzpicture}
\caption{Generating a direct multiplier. Both paths use the same range
checks (\S\ref{sec:lazy}) and code generator (\S\ref{sec:ir}).
The autotuner times each compiled multiplier on the target CPU
before choosing a schedule and budget.}
\label{fig:overview}
\end{figure}
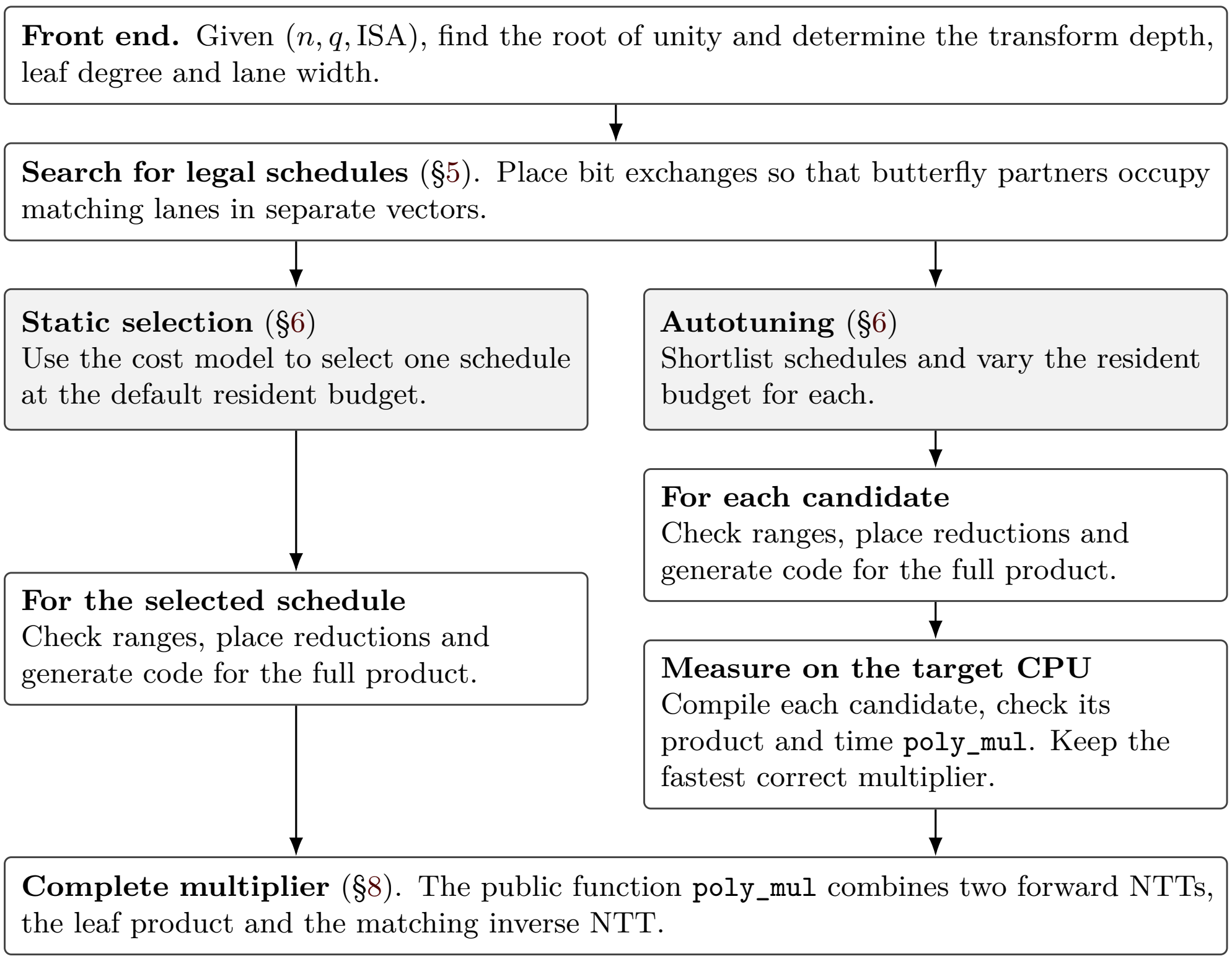

Given a ring dimension $n$, a modulus $q$ and a target instruction set,
LPMGen generates a multiplier for $\mathbb{Z}_q[X]/(X^n+1)$.
\autoref{fig:overview} shows the direct path for an odd prime $q$,
with C and Jasmin backends (\S\ref{sec:ir}).
For composite moduli or primes with too few roots of unity, LPMGen
can combine direct products by CRT (\S\ref{sec:crt}).
For a standalone forward NTT with a prescribed output layout, it
searches backwards from that layout (\S\ref{sec:backward}).

\paragraph{Front end.}
For a direct product, $q$ is an odd prime and $n$ a power of two.
The deepest radix-2 decomposition allowed by $q$ fixes the leaf
degree (\S\ref{sec:product}). LPMGen finds a root of the required order
or checks the one supplied. It selects $16$-bit lanes if
$2q\le 2^{15}-1$ and $32$-bit lanes otherwise.

\paragraph{Schedule selection.}
The search checks that each butterfly can run lane by lane
(\S\ref{sec:perm}). Static selection picks one legal schedule by
estimated cost. Autotuning instead pairs shortlisted schedules with
different resident budgets (\S\ref{sec:cost}).

\paragraph{Code generation.}
LPMGen generates code for one schedule under static selection and
for each candidate under autotuning. It places reductions and checks
ranges in the forward NTT, leaf product and inverse NTT
(\S\ref{sec:lazy}, \S\ref{sec:product}). The backends emit AVX2 or
AVX-512 intrinsics in C, or AVX2 code in Jasmin (\S\ref{sec:ir}).
The autotuner compiles each candidate, checks its output against
schoolbook multiplication and times the full product.

\paragraph{Output.}
All three kernels agree on roots, layout and coefficient ranges.
The public function
\texttt{poly\_mul(c, a, b)} accepts coefficients with $|a_i|,|b_i|\le q$ and
returns the product in natural order with coefficients in $[0,q)$.

% sections/04-permutation.tex
\section{Scheduling SIMD Permutations}
\label{sec:perm}

In the ML-KEM forward NTT, the last butterfly level pairs coefficients
at distance two. The two coefficients of each quadratic leaf are at
distance one. A layout that puts the butterfly partners in
corresponding lanes of two vectors may still leave the coefficients
of each leaf in adjacent lanes of one vector. We use the same
description of a layout to determine which butterflies we can perform
and which pairs the leaf multiplication can read directly.

\subsection{Layouts as placements of index bits}
\label{sec:perm-layout}

Let $n=2^m$ and let each vector have $\nu=2^t$ lanes. We distinguish
the \emph{logical index} $i=(b_{m-1}\cdots b_0)_2$ of a coefficient
from the \emph{physical slot} $p=(p_{m-1}\cdots p_0)_2$ that holds it.
The low $t$ bits of $p$ select a lane and the remaining bits select
a vector. We represent a layout by a permutation $\sigma$ of the $m$
bit positions. If $\sigma[k]=r$, the logical bit $b_k$ occupies
position $r$ in $p$. Thus
\[
  \operatorname{slot}_\sigma(i)=\sum_k b_k\,2^{\sigma[k]}.
\]
In natural order, $\sigma[k]=k$ for every $k$.

A butterfly at distance $d=2^k$ combines the coefficients at $i$ and
$i\oplus d$. Their logical indices differ only in bit $b_k$, so
their physical slots differ only in bit position $\sigma[k]$. If
$\sigma[k]<t$, the partners occupy different lanes of the same vector.
Otherwise, they occupy corresponding lanes of two vectors. We call
a level \emph{legal} if we can perform all its butterflies lane by
lane in the current layout. The condition is therefore
\begin{equation}
  \sigma[\log_2 d]\;\ge\;t .
  \label{eq:legal}
\end{equation}
In natural order, it suffices to test whether $d\ge\nu$. Once we
have permuted the coefficients, we must consult $\sigma$. In
particular, we can move an exchange past several levels if the bit
required by each level stays in a vector position. Hand-written
kernels exploit this freedom~\cite{seiler2018,dilithiumavx512}.

\subsection{Bit exchanges}

An exchange $P_{a,b}$ swaps physical bit positions $a$ and $b$ in
every slot index. For example, $P_{2,1}$ moves the coefficient in
slot $011_2$ to slot $101_2$. To make a butterfly level legal, we
exchange the lane position $l<t$ of its logical bit with a vector
position $v\ge t$. Each backend implements $P_{v,l}$ on a pair of
vectors. We check each available instruction sequence against the
same permutation of slots.

A familiar example is the transpose of a $\nu\times\nu$ tile. In the
notation of Franchetti and P\"uschel~\cite{spiral}, this is the stride
permutation $L^{\nu^2}_{\nu}$. It factors into $\log_2\nu$ interleave
rounds, each exchanging one lane bit with one vector bit. For $\nu=16$,
these rounds give the \texttt{shuffle8/4/2/1} sequence in the
hand-written AVX2 kernel for ML-KEM~\cite{seiler2018}. Treating the exchanges
individually lets us use rectangular tiles and interleave the rounds
with butterfly levels.

\subsection{Generating candidate chains}

For a given $(n,q)$ and target instruction set, LPMGen determines
the lane count $\nu$ and the distances $D=[n/2,n/4,\ldots,n/2^L]$
of the $L$ forward levels. In natural order,
the set of bits that must leave the lane positions to satisfy
\autoref{eq:legal} is
\[
  K=\{\log_2 d : d\in D\}\cap\{0,\ldots,t-1\}.
\]
For ML-KEM on AVX2, $n=256$, $L=7$, and $\nu=16$. The distances run
from $128$ down to $2$, so we encounter the bits in $K$ in the order
$3,2,1$. Bit $0$ can stay in a lane position throughout the transform.
For ML-DSA on AVX2, $\nu=8$ and the transform is complete, so the
corresponding order is $2,1,0$.

Consider a tile of $\rho$ vectors, where $\rho$ is a power of two.
The available vector positions, which we call \emph{carriers}, are
$S_\rho=\{t,\ldots,t+\log_2\rho-1\}$. For each $k\in K$ in transform
order, we choose a carrier $v\in S_\rho$ and append $P_{v,k}$ to an
ordered list of exchanges, or \emph{chain}. We can reuse a carrier
once we have performed the level that needed it. With $\log_2\rho$
choices for each bit, we obtain $(\log_2\rho)^{|K|}$ chains.

For ML-KEM with $\rho=4$, we have $S_\rho=\{4,5\}$. The following
table shows the layouts along one of the $2^3=8$ chains,
$[P_{5,3},P_{4,2},P_{5,1}]$. The bar separates vector positions from
lane positions. We omit the higher bits, which remain fixed.
\[
\begin{array}{l@{\quad}l}
\text{initial}  & b_5\,b_4\mid b_3\,b_2\,b_1\,b_0\\
P_{5,3}         & b_3\,b_4\mid b_5\,b_2\,b_1\,b_0\\
P_{4,2}         & b_3\,b_2\mid b_5\,b_4\,b_1\,b_0\\
P_{5,1}         & b_1\,b_2\mid b_5\,b_4\,b_3\,b_0
\end{array}
\]
Here $P_{5,1}$ moves $b_3$ back into a lane position. Consequently,
the level at distance eight must precede $P_{5,1}$. We can also
extend a chain after the last level by exchanging bits outside $K$
to suit the next operation.

The tile size $\rho$ counts the vectors scheduled together. The C
compiler allocates physical registers for the C backends, whereas
the Jasmin backend allocates them itself (\S\ref{sec:ir}). The cost
model in \S\ref{sec:cost} estimates the cost of spills for large tiles.

\subsection{Placing the exchanges}

A chain fixes the order of exchanges. We still have to decide where
each exchange falls among the butterfly levels. For a fixed chain we
use a directed acyclic graph with states $(j,h,\sigma)$, where $j$
is the next level, $h$ counts the exchanges already performed, and
$\sigma$ is the current layout. Let $m_h$ denote the pair of bit positions
in the next exchange. Applying $P_{m_h}$ gives the transition
\[
  (j,h,\sigma)\to(j,h{+}1,P_{m_h}\sigma).
\]
The other possible transition performs the next butterfly level,
\[
  (j,h,\sigma)\to(j{+}1,h,\sigma),
\]
and is available only if level $j$ satisfies \autoref{eq:legal}.

Each path from the initial state to a final state gives a legal
interleaving of the two ordered sequences, and every legal interleaving
defines such a path. When an exchange and a level can occur in either
order, both paths reach the same state. We exploit this property in a
dynamic program that compares the additive costs of paths at each
state (\S\ref{sec:cost}). We group complete schedules by final layout
to retain alternatives for the leaf multiplication. Limiting the beam
width can still eliminate a schedule that would run faster after
compilation.

For ML-KEM on AVX2, tile sizes $\rho=2,4,8$ give $1$, $8$, and $27$ chains, respectively.
The $\rho=8$ tile also gives $27$ chains for ML-DSA. Let $B_d$
denote the level at distance $d$. For ML-KEM, LPMGen selects the
following schedule by default.
\[
 B_{128}\,B_{64}\,B_{32}\,B_{16}\;P_{4,3}\;B_{8}\;P_{4,2}\;B_{4}\;P_{4,1}\;B_{2}\;P_{4,0}.
\]
All four exchanges use vector position $4$, but only the first
three enable the butterfly level that immediately follows. The last
exchange $P_{4,0}$ puts the two coefficients of each quadratic leaf
in corresponding lanes of two vectors, so
the multiplier in \S\ref{sec:product} can read them without a shuffle.

% sections/05-cost.tex
\section{Cost Models and Autotuning}
\label{sec:cost}

For ML-KEM on AVX2, $5197$ complete schedules remain after placement
and Pareto pruning. The corresponding counts are $968$ for ML-DSA
and $12495$ for $(n,q)=(1024,12289)$. In these experiments, every
remaining schedule passed the range checks in both directions
(\S\ref{sec:lazy}). Compiling all of them would be costly. We use an
additive model to prune partial schedules during placement. We
then select one complete schedule by estimated cost or compile
and time a subset.

For each edge of the graph in \S\ref{sec:perm}, the backend supplies
one or more instruction sequences. For each sequence we record its
effect on the layout, a dependency graph of micro-operations, and
counts of micro-operations by execution-port class, loads, stores,
and permutation rounds.

We compare two paths for dominance only if they reach the same state.
A path dominates another if its counts are no larger in any category
and smaller in at least one. These counts add along a path. We also
limit the number of paths retained by the beam search. At this step,
estimates of latency and register pressure can eliminate a path even
if no other path dominates it.

\paragraph{Ranking complete schedules.}
The counts alone tell us little about which operations can execute in
parallel. We therefore construct a single dependency graph for each
complete kernel. At each step we use the current layout to identify
the pairs of vectors on which the instructions operate. For a butterfly
at distance $2^k$, the vector slots differ in bit position $\sigma[k]$.
For an exchange $P_{v,l}$, they differ in position $v$.

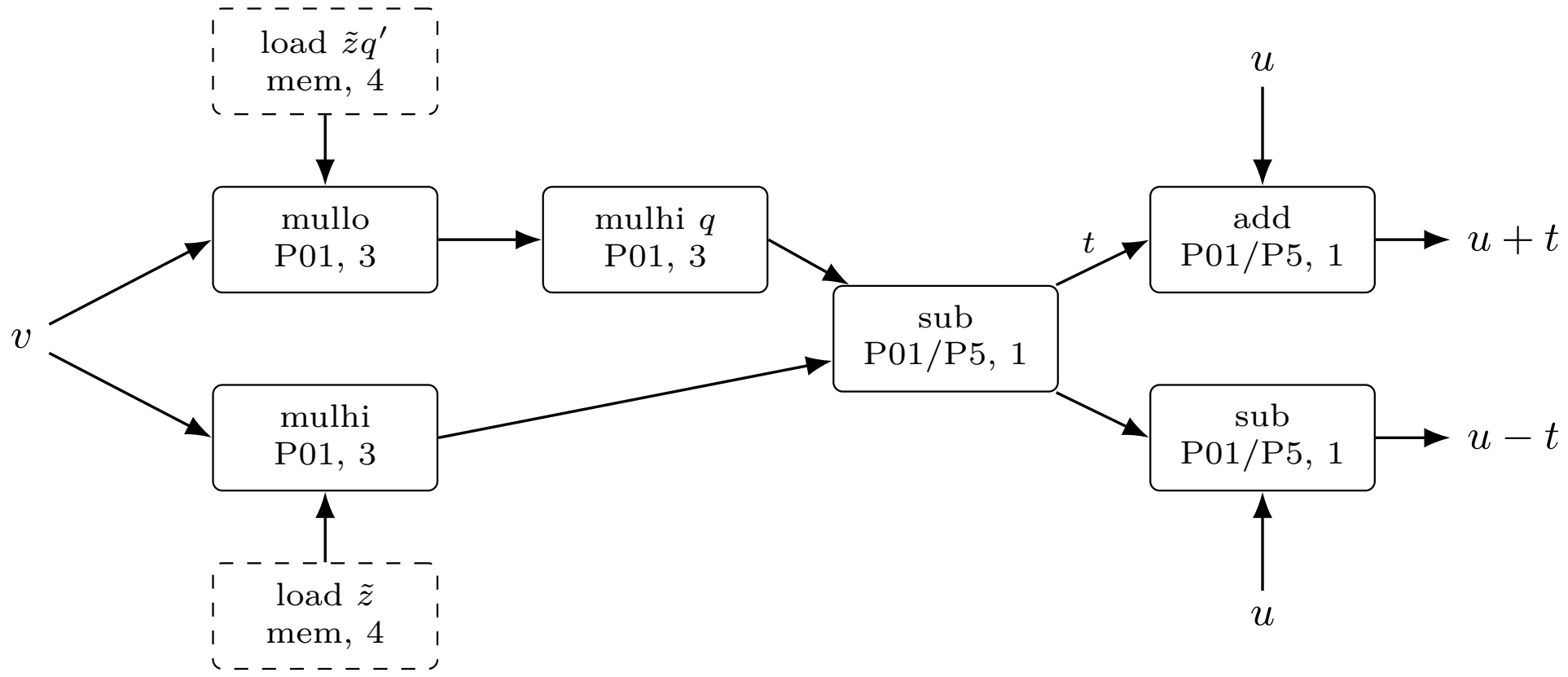
\begin{figure}[t]
\centering
\resizebox{0.94\linewidth}{!}{%
\begin{tikzpicture}[>=Latex,
  op/.style={draw,rounded corners=2pt,minimum width=17mm,minimum height=8mm,
             align=center,inner sep=2pt,font=\scriptsize},
  mem/.style={op,dashed},
  ext/.style={font=\small},
  edge/.style={->,semithick}]
% two multiplication branches on v, joined by the Montgomery difference
\node[ext] (v) at (0,0) {$v$};
\node[op]  (lo)  at (2.3, 0.75) {mullo\\P01, 3};
\node[op]  (hi)  at (2.3,-0.75) {mulhi\\P01, 3};
\node[mem] (lzq) at (2.3, 2.1)  {load $\tilde z q'$\\mem, 4};
\node[mem] (lz)  at (2.3,-2.1)  {load $\tilde z$\\mem, 4};
\node[op]  (hq)  at (4.8, 0.75) {mulhi $q$\\P01, 3};
\node[op]  (ms)  at (7.0, 0)    {sub\\P01/P5, 1};
\node[op]  (ad)  at (9.4, 0.75) {add\\P01/P5, 1};
\node[op]  (sb)  at (9.4,-0.75) {sub\\P01/P5, 1};
\node[ext] (u1)  at (9.4, 2.1)  {$u$};
\node[ext] (u2)  at (9.4,-2.1)  {$u$};
\node[ext] (o1)  at (11.3, 0.75) {$u+t$};
\node[ext] (o2)  at (11.3,-0.75) {$u-t$};
\draw[edge] (v) -- (lo.west);  \draw[edge] (v) -- (hi.west);
\draw[edge] (lzq) -- (lo);     \draw[edge] (lz) -- (hi);
\draw[edge] (lo) -- (hq);
\draw[edge] (hq.east) -- (ms);
\draw[edge] (hi.east) -- (ms);
\draw[edge] (ms) -- node[above,font=\scriptsize,pos=0.35]{$t$} (ad.west);
\draw[edge] (ms) -- (sb.west);
\draw[edge] (u1) -- (ad);      \draw[edge] (u2) -- (sb);
\draw[edge] (ad) -- (o1);      \draw[edge] (sb) -- (o2);
\end{tikzpicture}}
\caption{Micro-operations for a $16$-bit Montgomery butterfly.
For a twiddle $z$, the dashed nodes load its Montgomery representation
$\tilde z=zR\bmod q$ and the precomputed constant $\tilde z q'\bmod R$,
where $R=2^{16}$ and $q'=q^{-1}\bmod R$.
The two outputs are $u+t$ and $u-t$, with
$t=\operatorname{REDC}(v\tilde z)\equiv vz\pmod q$.
Each operation lists its eligible ports and latency in cycles.}
\label{fig:dag}
\end{figure}

We instantiate the appropriate micro-operation graph for each pair
and connect each input vector to its most recent producer.
\autoref{fig:dag} shows the graph for a $16$-bit Montgomery butterfly.
This construction gives the exact dependencies between vectors for
the chosen schedule. To estimate the execution time, we use a list
scheduler with two arithmetic ports, one shuffle port, and two memory
ports. A liveness analysis estimates the spill penalty when the peak
number of live vectors exceeds the register count. We rank schedules by increasing score, where
\[
  \operatorname{score}=\max\{\text{critical path},\ \text{makespan}\}+\text{spill penalty}.
\]
The \emph{critical path} is the longest dependency path measured in
cycles with unlimited execution ports. It bounds from below the
\emph{makespan}, the time the list scheduler needs with the port
limits above. We use latencies from recent Intel processors.

For static selection we treat scores within $2\%$ of the minimum
as tied and prefer schedules that keep more vectors resident across
levels. We then check the chosen schedule's ranges and generate code.

The score estimates register pressure before the backend groups
butterflies into blocks. The default ML-KEM block contains all $16$
coefficient vectors, as many as there are AVX2 vector registers.
Twiddles and temporary results also need registers. Smaller blocks
shorten live ranges but can add loads and stores between blocks.
Moving a lane exchange changes which vectors are live together and
which instructions compete for the same ports. The balance depends
on the compiler's register allocation and instruction scheduling
(\S\ref{sec:ir}). This differs from the setting of
SPHGen~\cite{sphgen2026}, where a closed-form model suffices to select
parameters for polynomial hash functions. Its steady-state loops differ
in work per iteration and require no exchanges between lanes.

\paragraph{Measuring complete products.}
As in ATLAS and FFTW~\cite{whaley2001atlas,fftw3}, we use measurements
on the target processor for the final selection. The autotuner
takes a shortlist from the legal schedules before the final static
ranking. It favors schedules with low estimated memory traffic or
few distinct twiddle vectors. It varies the resident budget
(\S\ref{sec:ir}) for each schedule and includes the static default.
LPMGen checks each candidate's layout and ranges, then generates
and compiles the full multiplier. We compare its output with
schoolbook multiplication and time \texttt{poly\_mul}. Each timing
includes the cost of the layout in all three kernels.

We compute the median single-call latency in each training round
(\S\ref{sec:eval-setup}). The autotuner saves the schedule and budget
with the lowest median across rounds for reuse in later builds.

% sections/06-lazy.tex
\section{Range Analysis and Lazy Reduction}
\label{sec:lazy}

The range check depends on the operation. A low-half multiplication
computes modulo $2^w$ by design, whereas a butterfly sum or difference
must fit in a signed $w$-bit lane. To determine how long we can defer
a reduction, we bound the stored representatives, whose magnitudes
may exceed $q/2$.

For a twiddle $z$ stored as $\tilde z$, the signed Montgomery
product~\cite{seiler2018} is $t=(v\tilde z-mq)/2^w$. The low half of
$v(\tilde z q')$ determines $m$ as in \autoref{eq:redc}. Since
$|m|\le 2^{w-1}$, we have
\begin{equation}
  |t|\;\le\;\frac{|v||\tilde z|}{2^{w}}+\frac{q}{2}.
  \label{eq:mont-bound}
\end{equation}
We store twiddles as centered representatives, so $|\tilde z|\le(q-1)/2$.
For the two outputs $u\pm t$ of a Cooley--Tukey butterfly, we add
the bound in \autoref{eq:mont-bound} to the bound on $|u|$. In the
inverse transform, the sum $u+v$ in a Gentleman--Sande butterfly can
double the incoming bound in a single level.

\paragraph{Placing reductions.}
For the forward NTT, we propagate integer bounds one level at a
time, rounding outwards. Whenever the next level could overflow,
we insert a reduction and resume the analysis with its guaranteed
output bound. If no available reduction suffices, we reject the
schedule.

In the $16$-bit inverse NTT, the analysis follows individual lanes
through the exchanges. Before combining two vectors, we check the
sum of the bounds in each pair of corresponding lanes. If any sum
exceeds the signed limit, we first consider the vector with the larger
maximum bound. We reduce it if that maximum exceeds $q$, then repeat
the test. If necessary, we apply the same rule to the other vector.
We reject the schedule if any lane still fails the test.

For ML-KEM, we obtain a forward output bound of $16546$ ($4.97q$),
well below $2^{15}-1$. A search for extremal inputs
reached $12481$. For ML-DSA, the forward output
bound is $5.02q$. Neither forward NTT needs an extra reduction.

The choice of bound makes a larger difference for $n=1024$ and
$q=12289$ in $16$-bit lanes. Allowing for growth of $q$ per level
would require a reduction after nine of the ten levels. The bound
in \autoref{eq:mont-bound} with centered twiddles requires only three
reductions. Seiler obtained the same count for this prime by a
different argument~\cite{seiler2018}.

\paragraph{Output bounds for Barrett reduction.}
The bound we assign to a reduced coefficient affects how soon we
must reduce it again. For $16$-bit lanes we use rounded Barrett
reduction with $v=\operatorname{round}(2^s/q)$,
\begin{equation}
  t=\left\lfloor\frac{va+2^{s-1}}{2^{s}}\right\rfloor,\quad r=a-tq,
  \qquad |r|\le\frac q2+\frac{q\,|a|}{2^{s+1}},
  \label{eq:barrett16}
\end{equation}
so the output is nearly centered. Using $q$ as the new bound would
overestimate the output bound by about a factor of two.

For $32$-bit lanes, let $B$ be the bound on $|a|$ at the point where
we insert the reduction. We search for a small multiplier $m$ and
a shift $s$ with $m/2^s\approx 1/q$ and use
\begin{equation}
  t=\left\lfloor\frac{am+2^{s-1}}{2^{s}}\right\rfloor,\quad r=a-tq,
  \qquad\text{subject to } Bm+2^{s-1}\le2^{31}-1,
  \label{eq:barrett32}
\end{equation}
where the constraint prevents overflow in both the multiplication
and the rounding addition. For each
fixed quotient $t$, the remainder $a-tq$ increases with $a$. We can
therefore compute the exact output interval by checking the endpoints
of each quotient interval within $[-B,B]$, using only integer
arithmetic. The \texttt{reduce32} routine for ML-DSA corresponds to $m=1$ and
$s=23$.

If no suitable pair $(m,s)$ satisfies the constraint, we keep the
coefficients in $32$-bit lanes and compute the reciprocal product
in $64$ bits. With $R=2^{32}$ and
$v=\lfloor(R+\lfloor q/2\rfloor)/q\rfloor$, we obtain
\begin{equation}
  t=\left\lfloor\frac{av+R/2}{R}\right\rfloor,\quad r=a-tq,
  \qquad |r|\le\left\lceil\frac q2\right\rceil+\left\lceil\frac{B\,|vq-R|}{R}\right\rceil .
  \label{eq:barrett-wide}
\end{equation}
The wider multiplication makes this variant more expensive. Of the
thirteen parameter sets in our main experiments, only the two qTESLA
sets require any $32$-bit reductions.

The first Gentleman--Sande sum in the inverse NTT and the additions
in the leaf multiplication require $2q\le 2^{15}-1$ for our $16$-bit
implementation. For example, $q=18433$ fits in a signed $16$-bit
lane, but $2q$ does not, so LPMGen uses $32$-bit lanes. The initial
bound for the inverse NTT depends on the output of the leaf
multiplication and the point at which we normalize. We describe how
we reconcile these bounds in \S\ref{sec:product}.

Xu et al.~\cite{plantardcodegen} also use static bounds to insert
reductions before overflow in NTTs for ML-KEM, ML-DSA, and Falcon.
In LPMGen, the placement depends on the selected schedule. For example,
an exchange in the $16$-bit inverse changes which lane bounds we add
at the next butterfly. For AVX2 we use Barrett reduction rather
than the Plantard variant designed around scalar multiply--accumulate
instructions~\cite{plantard}.

% sections/07-product.tex
\section{Leaf Multiplication and the Inverse NTT}
\label{sec:product}

The two forward NTTs of a direct product over an odd prime field
use the same schedule. To multiply their outputs, we recover the
residue in each lane from that schedule and use the bounds from
\S\ref{sec:lazy} to determine whether the leaf kernel can consume
the coefficients directly.

After $L$ radix-2 levels, $X^n+1$ splits into $2^L$ factors
$X^d-\zeta_s$ of degree $d=n/2^L$. This decomposition requires a
primitive $2^{L+1}$-th root of unity in $\mathbb{Z}_q$, which exists
exactly when $2^{L+1}\mid q-1$. Thus
\[
  L_{\max}=\min\bigl(\log_2 n,\ v_2(q-1)-1\bigr),\qquad d_{\min}=n/2^{L_{\max}},
\]
where $v_2$ denotes the $2$-adic valuation. For ML-DSA,
$d_{\min}=1$ and the NTT is complete. For ML-KEM, $q-1=13\cdot2^8$,
so $L_{\max}=7$ and the leaves are quadratic. Keeping $q=3329$ and
increasing $n$ to $1024$ still allows only seven levels, so a direct
product then requires support for degree-eight leaves and their
arithmetic.

Let $\psi$ be a primitive $2^{L+1}$-th root of unity. In transform
order, the constant for leaf $s$ is
$\zeta_s=\psi^{2\operatorname{brv}_L(s)+1}$, where
$\operatorname{brv}_L$ reverses $L$ bits. As $s$ ranges from $0$ to
$2^L-1$, the $\zeta_s$ run through the distinct roots of $Y^{2^L}+1$.
Substituting $Y=X^d$ gives $\prod_s(X^d-\zeta_s)=X^n+1$ in
$\mathbb F_q[X]$. Within each leaf, we use schoolbook multiplication
and replace $X^d$ by $\zeta_s$ to obtain
\begin{equation}
  c_k=\sum_{i+j=k}a_ib_j\;+\;\zeta_s\!\!\sum_{i+j=k+d}\!\!a_ib_j,\qquad 0\le k<d.
  \label{eq:leaf}
\end{equation}

The schedule determines which of these constants each lane needs.
At every level, LPMGen recovers the logical coefficient index from
the current layout and uses it to select the twiddle and check the
butterfly partner before emitting the twiddle vector. A change in
schedule therefore requires recomputing the indices, including
those that select $\zeta_s$ in the final layout for $d\ge 2$.

In a quadratic leaf the two coefficient indices differ only in bit~$0$.
If the two coefficients occupy adjacent lanes of one vector, the
cross products in \autoref{eq:leaf} require shuffles. If bit~$0$ is
a vector bit, the coefficients occupy corresponding lanes of two
vectors. We can then evaluate \autoref{eq:leaf} with five lane-wise
Montgomery multiplications and no shuffles. This explains the last
exchange in the ML-KEM schedule of \S\ref{sec:perm}. The search can
omit that exchange, in which case LPMGen generates the leaf kernel
for the resulting layout.

For $d\ge 4$, the packed implementation gathers the coefficients of
each leaf and accumulates the $d$ terms of \autoref{eq:leaf} for
each $c_k$, inserting a Barrett reduction only when the analysis
of \S\ref{sec:lazy} finds that the next addition might overflow.

\paragraph{Reversing the schedule.}
Because each exchange is its own inverse, we traverse the forward schedule
backwards, replacing each Cooley--Tukey level by a Gentleman--Sande
level on the same vector pairs. For each lane, we check that the
Montgomery representations of the twiddles satisfy
$z_{\mathrm{fwd}}z_{\mathrm{inv}}\equiv R^2\pmod q$. Reversing the
exchanges restores natural coefficient order.

\paragraph{Bounds at kernel boundaries.}
Let $F$ bound the forward outputs, let $H(F)$ bound the leaf outputs
when both operands are bounded by $F$, and let $U$ be the largest
signed lane value. We can pass the forward outputs directly to the
leaf kernel if it accepts unreduced inputs, $F\le U$, $H(F)\le U$,
and the inverse NTT can accept the bound $H(F)$. Otherwise we use
the bound expected by the leaf kernel after input preparation. If a
range conversion is needed, we apply it to both operands without
changing the layout.

For the default ML-KEM multiplier on AVX2, the quadratic multiplication
accepts $F=16546$ directly and passes an output bound of $4q$ to the
inverse NTT. Neither forward output needs a separate reduction pass.
For a standalone inverse NTT, the caller must respect the input bound
of that particular kernel.

The leaf multiplication contributes a factor of $R^{-1}$ and the
unnormalized inverse contributes $2^L$. Montgomery multiplication by
$R^2/2^L$ contributes the remaining factor $R/2^L$. The three factors
cancel for both complete and incomplete transforms. On $16$-bit lanes,
we normally scale the inputs as we load them. On $32$-bit
lanes, we incorporate the normalization into the last level's twiddles.
To meet the canonical output requirement of \texttt{poly\_mul},
the inverse reduces
the coefficients to $[0,q)$ in registers before the final stores.

\paragraph{Fusing normalization into the first inverse level.}
\label{sec:jasmin-fusion}
The ML-KEM AVX2 Jasmin backend can exploit the $4q$ input bound
to delay normalization by one addition or subtraction. Both $a+b$
and $a-b$ fit in signed $16$-bit lanes because $8q=26632<2^{15}$.
Write $M(x,y)=xyR^{-1}\bmod q$, let $f=R^2/128\bmod q$, and let
$z$ be the inverse butterfly's Montgomery twiddle. The two outputs
are congruent to
\[
  M(a+b,f) \qquad\text{and}\qquad M(a-b,M(z,f)).
\]
The generator precomputes the centered representative of $M(z,f)$.
This replaces three vector Montgomery products per pair with two,
saving eight across the first level. The generator propagates new
bounds through the remaining levels because the representatives
can differ from those obtained by scaling the inputs separately.

For a final vector bounded by $9q$, we can also compute the
canonical residue directly. Set $u=x+9q$ in an unsigned lane.
Since $0\le u\le18q<2^{16}$ and $20159q=2^{26}+447$, the error in
$20159u/2^{26}$ relative to $u/q$ is nonnegative and less than
$1/q$. Their floors therefore agree. An unsigned high multiply
and a ten-bit shift give the quotient. For $|x|<q$ we simply
take the unsigned minimum of $x$ and $x+q$. Vectors outside the
larger bound undergo centered reduction before this minimum.

% sections/07-crt.tex
\section{Modulus Selection and CRT Reconstruction}
\label{sec:crt}

A direct NTT multiplier requires an odd prime modulus and enough
vector positions to accommodate the leaves left by the transform.
When missing roots make those leaves too large, or when the target
modulus is composite, LPMGen can compute the product over several
prime fields. A generated C wrapper converts the inputs for each
multiplier and reconstructs the result coefficient by coefficient.

If $q=\prod_i p_i$ is square-free and each $p_i$ supports a direct
product, the Chinese remainder theorem (CRT) determines each output
coefficient uniquely in $[0,q)$ from its residues modulo the $p_i$.
This argument requires no bound on the integer convolution, but it
fails when $q$ has repeated factors because residues modulo its
distinct prime factors then leave the result ambiguous.

For $n=256$ and $q=25570049=3329\cdot7681$, for example, the
two multipliers use quadratic and linear leaves, respectively.
Their internal layouts can differ because both return coefficients
in natural order.

An alternative is to recover the integer product from residues
modulo auxiliary primes. The choice of primes now depends on the
magnitudes of the inputs. After centering the operands modulo $q$,
we set $h=\lfloor q/2\rfloor$ and use $s=h$ by default. If the caller
guarantees $|b_i|\le S$ after centering, we use $s=\min(S,h)$.

Each coefficient $c_k$ of the negacyclic product is a sum of $n$
signed terms of magnitude at most $hs$. We choose the primes so that
\[
  |c_k|\le B=nhs,\qquad 2B<P=\prod_i p_i<2^{62}.
\]
The lower bound $2B<P$ ensures that all integers in $[-B,B]$ have
distinct residues modulo $P$, since equality would identify $-B$
with $B$. The implementation imposes the upper limit on $P$.
If an input bound exceeds an auxiliary prime, the wrapper reduces the
input modulo that prime before narrowing it to the target lane width.

\paragraph{Reconstruction.}
For each coefficient, let $M$ be the product of the primes processed
so far and $x\in[0,M)$ the corresponding CRT solution. Initially
$x=0$ and $M=1$. Given the residue $r\in[0,p)$ for the next prime
$p$, we compute the Garner digit $d$ and update the solution.
\[
 d=((r-x)M^{-1})\bmod p,\qquad x'=x+Md,\qquad M'=Mp.
\]
Adding $Md$ preserves all earlier congruences and gives
$x'\equiv r\bmod p$. Since $0\le d<p$, we also have $0\le x'<M'$.
When the primes factor $q$, the final value is already in $[0,q)$.
For an integer lift, the scalar implementation centers the final
value modulo $P$ and reduces the resulting integer modulo $q$.

For power-of-two $q$ on x86, the vector implementation can instead
center the last Garner digit. Let $M$ be the product of the primes
preceding the last prime $p$, so $P=Mp$. Since $0\le x<M$ and the
centered digit lies between $-(p-1)/2$ and $(p-1)/2$, the resulting
representative lies in
$[-(P-M)/2,(P+M)/2)$. This interval contains $[-B,B]$ if
$P-M\ge 2B$. The vector implementation also requires $M<2^{30}$.
If either condition fails, LPMGen uses scalar reconstruction.

\paragraph{Selecting auxiliary primes.}
We consider sets of at most four distinct primes from a finite pool.
For each prime we estimate the cost of a direct product using a
canonical schedule. We also account for input reductions modulo each
prime, staging at the chosen lane widths, and reconstruction.

A depth-first search adds primes in increasing order, checking the
limit $2^{62}$ before each multiplication. Since all multiplier costs
are nonnegative, the cost accumulated for the multipliers so far is
a lower bound on their total cost. We strengthen this bound by adding
a lower bound on staging and reconstruction. An additional prime can
change the reconstruction method, so we take the smaller of the
applicable scalar and vector bounds.

We retain up to six covering sets with the lowest estimated costs.
Once we have six, we prune a branch if its lower bound exceeds the
sixth set's cost. We break ties by preferring fewer primes, then
larger $P$, then lexicographic order. LPMGen generates multipliers
for the first set and lists up to five alternatives in its report.

% sections/07-small.tex
\section{Forward NTTs with a Prescribed Output Layout}
\label{sec:backward}

In a complete product we can adapt the leaf multiplication to the
output order of the forward NTT. If the multiplier is already fixed,
we can instead choose the order in which we prepare the inputs to
the first butterflies. We study two interfaces from FastPQ~\cite{fastpq}.
The ML-KEM kernel takes $128$ bytes of sampler input and returns
$256$ transformed coefficients in standard order. The ML-DSA kernel
takes $256$ signed bytes in $[-4,4]$ and returns the coefficients in
the order expected by its multiplier, called \emph{hat}.

\subsection{Searching backwards from the output}

The incomplete ML-KEM NTT keeps each pair of adjacent $16$-bit
coefficients together, so we treat the pair as one $32$-bit word.
For ML-DSA, a word holds one coefficient. We apply the layout
notation of \S\ref{sec:perm-layout} to word indices. A vector holds
$2^k$ words, with $k=3$ on AVX2 and $k=4$ on AVX-512. Within a pair
of registers, positions $0,\ldots,k-1$ select a word and position $k$
selects the register. All higher positions remain fixed.

The last $k+1$ butterfly levels process logical bits $j=k,\ldots,0$
in that order. Immediately before level $j$, the two partners must
occupy the same word position in different registers, so
$\sigma[j]=k$. We use this condition to search in reverse order.
If a move $M$ maps input positions to output positions and the
layout after the move is $\sigma$, the preceding layout is
$\pi=M^{-1}\circ\sigma$.

\begin{enumerate}
\item For standard order, start with the identity layout and $j=0$.
For \emph{hat}, swap positions $0$ and $k$ in the identity layout.
The last butterfly is already legal in this layout. Omit its trailing
shuffle and start at $j=1$.
\item For each allowed move, compute $\pi$ and retain the move only
if $\pi[j]=k$. Prepend it to the schedule and recurse on $(j+1,\pi)$.
\item At $j>k$, record the entry layout and the sequence of moves in
forward order. Replay the schedule to check every butterfly partner's
logical index and the final layout. Bit $k$ is fixed in the entry
layout, so we can permute the inputs within each vector.
\end{enumerate}

For example, an AVX2 unpack can fill output positions $(0,1,3)$
from input positions $(3,0,1)$. If the output is in standard order,
logical bit $0$ must have occupied position $3$ before the unpack.
This is precisely the position required for the last butterfly.
Swapping positions $1$ and $3$ instead would leave bit $0$ in a lane,
so we reject that move.

We allow exchanges, unpacks, and splits, plus a permutation of
quarters on AVX-512. With one move at each indicated level, we obtain
eight ML-KEM schedules on AVX2 and sixteen on AVX-512. For ML-DSA
the corresponding counts are four and eight.

\subsection{Folding arithmetic into input preparation}
\label{sec:fold-input}

\paragraph{ML-KEM.}
For $\eta=2$, each nibble represents a sample in $[-2,2]$, obtained
by subtracting the population counts of its two pairs of bits.
FastPQ uses this small range to tabulate the first level. Extending
the lookup to the second level requires only three distinct twiddle
multipliers.

Let $x,y,z,w$ be four coefficients at the same offset in successive
quarters of the input, spaced $64$ coefficients apart. The first
twiddle is $t=-1600$ and the next two are $a=-749$ and $b=-40$.
Since $ta=b$ and $tb=-a$ modulo $3329$, the first two levels give
\[
 (x+tz)\pm(ay+bw),\qquad (x-tz)\pm(by+aw).
\]
For each multiplier $c$, we choose integers $u,v$ such that $c=uv$,
$0<u<256$, and $2|v|\le127$. Thus $v$ times any sample fits in a
signed byte. A byte lookup supplies this product, and a multiply-add
with unsigned weights $(u,0)$ or $(0,u)$ selects the required byte
and scales it to a signed $16$-bit value. For example, $a=107\cdot(-7)$.
The magnitude of each sum above is at most
$2(1+|t|+|a|+|b|)=4780$, so the sums also fit in $16$ bits.

We arrange the bytes in the entry layout found by the search. AVX2
performs lookups within $128$-bit lanes and interleaves the nibbles.
AVX-512 uses VBMI to permute bytes across lanes.

\paragraph{ML-DSA.}
The same two-level identity holds with the ML-DSA roots. For each
twiddle we tabulate its centered product with each possible input
and use in-register permutations for the lookup. All nine entries
fit in one AVX-512 register, whereas an AVX2 register holds only
eight words. On AVX2 we therefore index by magnitude and restore
the sign.

For an input $y$ and twiddle $w$ at a later level, we estimate the
quotient $\lfloor yw/q\rfloor$ by
$\lfloor yu/2^{32}\rfloor$, where $u$ is the nearest integer to
$2^{32}w/q$. For $|y|\le B$, rounding $u$ changes the quotient before
flooring by at most $B/2^{33}$. We therefore bound the magnitude of
the reduced product by $q+\lfloor Bq/2^{33}\rfloor$. LPMGen checks
the butterfly sums and the final output against their bounds.

For GCC, the C emitter uses empty inline assembly with a read--write
vector operand. For ML-KEM this keeps the Montgomery product
in a register for both butterfly outputs so that GCC need not
recompute a sum when it reassociates the arithmetic. For ML-DSA we also constrain the
modulus vector to encourage a single vector multiply by $q$.
The constraint emits no instruction and applies to all schedules
on both vector widths. Clang omits it. Defining
\texttt{LPM\_NO\_PIN} disables it for GCC.

Folding the second level replaces modular arithmetic with additional
table operations. The generator can emit either version for a given layout.

% sections/08-ir.tex
\section{From a Schedule to SIMD Code}
\label{sec:ir}

The intermediate representation (IR) in \autoref{tab:ir} connects
the schedule of each direct kernel to the instructions emitted for
it. This includes the prime-field multipliers in a CRT product.
On AVX2, the default C and Jasmin backends share a SIMD program, whereas
AVX-512 uses a separate lowering. The fused
ML-KEM inverse of \S\ref{sec:jasmin-fusion} uses a separate Jasmin
generator that reads the same layout schedule.

The CRT wrapper needs only a description of the prime-field
multipliers and the reconstruction constants. The specialized
forward NTTs of \S\ref{sec:backward} have their own arithmetic
plans and x86 code generators.

\begin{table}[t]
  \centering\small
  \setlength{\tabcolsep}{4pt}
  \caption{Information recorded and checked during direct kernel generation.}
  \label{tab:ir}
  \begin{tabular}{@{}p{0.19\linewidth}p{0.40\linewidth}p{0.34\linewidth}@{}}
    \toprule
    Layer & Representation & Checks \\
    \midrule
    Semantic & \raggedright $n$, $q$, root, direction, butterfly pairs, twiddles,
      bounds, reductions, normalization &
      \raggedright $\mathrm{hi} = \mathrm{lo} \oplus d$ for each pair, output in range,
      one normalization per inverse \tabularnewline
    \addlinespace
    Schedule & \raggedright Instruction set, lane width, layout, vector pairs,
      exchange placement and implementation, blocking &
      \raggedright Every level present and each required reduction applied once \tabularnewline
    \addlinespace
    Micro-program & \raggedright Fixed-width code and bounds for a Montgomery
      product or reduction &
      \raggedright Output lies in the required interval \tabularnewline
    \addlinespace
    SIMD & \raggedright Virtual registers and packed operations &
      \raggedright Each register defined once, each instruction available \tabularnewline
    \bottomrule
  \end{tabular}
\end{table}

A reduction illustrates how the checks fit together. Once the
semantic layer records where a bound must hold, the schedule must
account for the corresponding reduction exactly once. Given the
input bound, the reduction's micro-program must guarantee an output
interval contained in the required interval. The same check applies
to Montgomery products. Before the backend emits source code, the
SIMD validator rejects instructions unavailable on the target,
such as packed $64$-bit low multiplication on AVX2.

\paragraph{Blocking and instruction selection.}
We group vector pairs into \emph{resident components} closed under
the dependencies between pairs. Within a component, we keep values
in vector temporaries across levels and load each distinct twiddle
vector once. Values pass through memory between components.

The \emph{resident budget} limits the number of vectors per component
without assigning them to physical registers.
For $16$-bit AVX2 targets with at most sixteen vectors, the default
puts the whole polynomial in one component. A smaller component can reduce register pressure at the cost of
additional memory traffic. We tune the budget together
with the schedule (\S\ref{sec:cost}).

The schedule determines where butterflies and reductions occur,
while the backend selects instruction sequences for the target ISA
and lane width. On AVX2 the exchange width selects one of four
sequences. Wider exchanges use \texttt{vperm2i128} or
\texttt{vpunpck*qdq}, whereas $32$- and $16$-bit exchanges use
shifts and blends. On AVX-512 the exchange and coefficient width
directly determine the indices for a two-source variable permutation.

\paragraph{Register allocation.}
The C backend emits one variable per vector and leaves register
allocation and instruction scheduling to the compiler. The default AVX2
Jasmin backend~\cite{almeida2017jasmin} uses the same schedule, constants, and reductions
for the forward NTT, leaf multiplication, and inverse NTT. Because
Jasmin requires register variables to reside in physical registers,
the backend must insert spills and reloads explicitly.

After reserving a scratch register for each operand and one for the
result, we allocate registers by a linear scan of the live intervals
in order of their starting positions. If no register is free, we
spill the value whose interval ends last and reload it before each
use. Replaying the allocated and unallocated programs in parallel
then checks that each read returns the value specified by the
original SIMD program. We tested all three Jasmin kernels for each
of the thirteen main AVX2 parameter sets (\S\ref{sec:testing}).

\subsection{Constant-time implementation}
\label{sec:constant-time}

Our analysis covers the direct AVX2 and AVX-512 kernels for the forward
NTT, leaf multiplication and inverse NTT. It excludes the scalar CRT
wrapper of \S\ref{sec:crt}. We treat all input
coefficients as secret. The ring parameters, input bounds, buffer addresses
and selected schedule are public. We compare two executions of the same
kernel on any two inputs satisfying its bounds.

\paragraph{Control flow and memory accesses.}
The generator places reductions using bounds that hold for all admissible
inputs (\S\ref{sec:lazy}). The emitted kernel never tests a coefficient
to decide whether to reduce it. The schedule fixes the butterfly pairs,
leaf packing and twiddle offsets. Loops have public trip counts, and each
load or store uses a fixed offset or one affine in a public loop counter.
Jasmin spills and reloads use slots assigned at generation time.
Even the AVX-512 permutations \texttt{vpermt2w} and \texttt{vpermt2d}
take their indices from constant vectors derived from the layout.
In the small-input lookups of \S\ref{sec:fold-input}, coefficients
select entries within vector registers. The tables are loaded from
fixed addresses. Thus the two executions follow the same control flow
and access the same sequence of addresses.

\paragraph{Instruction selection.}
Montgomery and Barrett reductions use fixed sequences of packed integer
operations. For example, \texttt{vpmullw} and \texttt{vpmulhw} produce the
low and signed high halves of a $16$-bit product, and \texttt{vpmuldq}
widens signed $32$-bit products to $64$ bits. No SIMD kernel uses
integer division or remainder on coefficients. To map $-q<x<q$ to
$[0,q)$, the generator emits an arithmetic right shift by $w-1$ in
each $w$-bit lane, a bitwise AND with $q$ and an addition to $x$.
The shift yields an all-ones mask exactly when $x<0$, so the same
three operations handle both signs.

\paragraph{Timing assumptions.}
The resulting kernels are constant-time if compilation preserves the
control flow and address trace above and if the target instructions
have operand-independent timing for secret data. On Intel processors,
one must check the emitted machine instructions against Intel's
data operand independent timing list and the processor's timing mode
requirements~\cite{intel-doit}. On some processors, the timing of
\texttt{vpmuldq} can depend on its operands under certain
\texttt{MXCSR} settings~\cite{intel-mcdt}. Our analysis concerns the
generated SIMD program. The benchmarks in \S\ref{sec:eval} do not
verify these assumptions for the compiled binaries.

% sections/09-testing.tex
\section{Differential Testing}
\label{sec:testing}

We tested all thirteen parameter sets in \autoref{tab:product-corpus}
on AVX2 and AVX-512, including qTESLA-p-III at $n=2048$.
On both instruction sets we also paired its modulus $q=856145921$
with $n=256$ to stress Barrett reduction with $32$-bit lanes and a
$64$-bit reciprocal product (\S\ref{sec:lazy}).

For each configuration we checked $2000$ products against schoolbook
multiplication modulo $X^n+1$ and $q$. The first three input pairs
were $(0,0)$, $(X^{n-1},X)$ and two polynomials with all coefficients
equal to $q$ and $-q$, respectively. We drew the remaining inputs
coefficient by coefficient from $[-q,q]$.

The reference casts $a_i$ to \texttt{int64\_t} before multiplying by $b_j$
and reduces each product to $[0,q)$ before accumulation. For each output
index $k$, exactly one $j$ per $i$ satisfies $i+j\equiv k\bmod n$.
We subtract the residue when $i+j\ge n$ and add it otherwise.
Thus $|a_i b_j|\le q^2<2^{60}$ and every partial sum has magnitude at
most $n(q-1)<2^{41}$, even for qTESLA-p-III. Both fit in signed $64$-bit
integers. We reduce the final sums to $[0,q)$ before comparison.

We tested both output aliases and guarded every buffer. All $28$
configurations ($13\times 2+2$) also passed $50$ further trials each with
AddressSanitizer and UndefinedBehaviorSanitizer.
We tested ten additional rings from the NGCC submissions on
AVX2 (\S\ref{sec:eval-ngcc}).

For all thirteen main AVX2 parameter sets, the multipliers built
from Jasmin kernels passed the same driver. On the tested inputs,
each Jasmin kernel also agreed coefficient by coefficient with its
generated C counterpart.

For ML-KEM, we tested the tuned AVX2 Jasmin multiplier with the
fused inverse described in \S\ref{sec:jasmin-fusion}. We compared
that inverse with an independent scalar inverse on 100,000 inputs
and checked 10,000 complete products against schoolbook multiplication.

% sections/10-evaluation.tex
\section{Evaluation}
\label{sec:eval}

We compare complete AVX2 products for ML-KEM and ML-DSA with
\texttt{pq-crystals} (\S\ref{sec:eval-compare}) and forward NTTs
with Anthropic's FastPQ (\S\ref{sec:sampled}).
A complete product includes two forward transforms, the leaf product and the inverse.
The FastPQ comparison fixes the input representation and output
order of a single forward transform.

Sections~\ref{sec:eval-breadth} and~\ref{sec:eval-ngcc} cover
23 distinct prime-modulus $(n,q)$ pairs on AVX2, including ten from
NGCC submissions. Section~\ref{sec:saber-comparison} compares
complete products in Saber's ring using auxiliary primes.

\subsection{Experimental Setup}
\label{sec:eval-setup}

\paragraph{Hardware.}
The experimental platform is a Dell PowerEdge R750 with two Intel
Xeon Platinum~8380 processors (Ice Lake-SP, x86-64, family~6,
model~106, stepping~6). Each socket has 40 physical cores and
60\,MiB of shared L3 cache. Each core has a 48\,KiB L1 data cache,
a 32\,KiB L1 instruction cache and a 1.25\,MiB L2 cache.
With Hyper-Threading enabled, the 80 physical cores provide 160
logical CPUs across two NUMA nodes. Both processors support AVX2
and AVX-512, including the F, DQ, BW, VL and VBMI extensions.

\paragraph{Operating environment.}
The server runs Linux \texttt{3.10.0-1160.el7.x86\_64} with
503\,GiB of memory visible to the kernel. The virtualization check
(\texttt{systemd-detect-virt}) returned \texttt{none}.
We could not confirm exclusive access to the server.

\paragraph{Core affinity and frequency.}
We pinned the timing thread to logical CPU~2 on NUMA node~0 with
\texttt{taskset}. We could not verify whether its sibling (CPU~82)
was idle. The processors have a base frequency of 2.30\,GHz and a
maximum turbo frequency of 3.40\,GHz. The \texttt{intel\_pstate}
driver reported a minimum frequency of 800\,MHz. Intel Turbo Boost
was enabled (\texttt{no\_turbo=0}).

\paragraph{Toolchain.}
We built the generator with OCaml~4.13.1 and used GCC~12.3.0
for the C implementations. We repeated the small-input NTT and
Saber comparisons with Clang~21.1.8. We used GNU Binutils~2.38
to assemble and link the code. For each small-input NTT and Saber
kernel, GCC and Clang used the same optimization and ISA flags:
\texttt{-O3 -march=x86-64 -mtune=native -mavx2}. We added
\texttt{-mno-avx512f} for AVX2 kernels except the Saber references,
which used \texttt{-fno-lto}. For the AVX-512 NTTs we enabled
F, BW, VL, DQ and VBMI. The Saber timing harness used GCC for
both builds. We rebuilt all kernels from source on the R750.

\paragraph{Cycle counter.}
We used \texttt{perf\_event\_open} to pin a hardware counter to the
timing thread and count core cycles spent in user mode
(\texttt{cycles:u}). At each end of the timed interval we read the
counter with \texttt{RDPMC}, placing an \texttt{LFENCE} on either
side of the read. We repeated a measurement if the counter mapping
changed. Since the counter follows the core clock, converting
these cycles to seconds at the base frequency would be inaccurate.

\paragraph{Sampling and statistics.}
We report single-call latency throughout. Each sample measures one
invocation on fresh inputs.
We randomized the order of the implementations for each sample
and restored identical inputs before each timed call. Input
preparation and copying by the harness fall outside the timed
interval. Copies required by the product interface, loop overhead
and counter overhead are included. In each of seven rounds we discarded
the first $32$ calls per entry as warm-up and kept the next $512$ timings.

For each implementation we take the median of the $512$ samples
in each round, then report the median of those seven values in
user-mode core cycles. For round $r$, let $G_r$ and $B_r$ be the
round medians for LPMGen and the baseline. The column headed
\emph{Saved} gives the median of $100(1-G_r/B_r)$ over rounds.
Positive values favor LPMGen. Pairing keeps the two times from the
same round together even when both vary across rounds.

We include a second entry for the reference function in the
randomized order. Let $D$ be the largest absolute difference
between the two reference medians over the seven rounds. We report
a direction only if all seven $B_r-G_r$ have the same sign and
$|B_r-G_r|>\max(1,D)$ in every round. Equality at the threshold
leaves the comparison unresolved, as indicated by $\dagger$.

\paragraph{Automatic schedule selection.}
LPMGen's autotuner selects a schedule before the final timing run
(\S\ref{sec:cost}). The full single-call search tested $32$ schedules
for ML-KEM and $64$ each for ML-DSA and NewHope-1024. We compiled
each schedule with resident budgets of $2$ and $16$ vectors per
component (\S\ref{sec:ir}). Including the default, we timed $65$,
$129$ and $129$ candidates, respectively.

For FastPQ we tuned separately for each scheme, compiler and ISA.
On AVX2 we timed $16$ ML-KEM and $8$ ML-DSA kernels, and on AVX-512
we timed $32$ and $16$, respectively. For each target we chose
the candidate with the lowest median across seven training rounds.
We then timed it on fresh seeds for seven evaluation rounds.

\paragraph{Correctness checks.}
We checked the direct AVX2 products for all 23 rings against
schoolbook multiplication on $1000$ input pairs per ring, including
cases where the output aliases either input. We also checked the
eight NGCC comparisons on $300$ input pairs each. The broader test
procedure appears in \S\ref{sec:testing}.

\subsection{Complete AVX2 products for ML-KEM and ML-DSA}
\label{sec:eval-compare}

\autoref{tab:avx2-official} compares complete products using the
single-call protocol of \S\ref{sec:eval-setup}. Each call includes two
forward NTTs, multiplication in the NTT domain and one inverse NTT.

\paragraph{C against assembly.}
LPMGen's C multiplier and our baseline built from \texttt{pq-crystals} assembly
accept inputs in $[-q,q]$ and return coefficients in $[0,q)$ in natural
order. We time operand copies for in-place routines and include
\texttt{reduce\_avx} and vector corrections for ML-KEM and the arithmetic
of \texttt{poly\_reduce} and \texttt{poly\_caddq} for ML-DSA.
A caller that accepts signed residues could omit these corrections.

\begin{table}[htbp]
\centering\small
\caption{Median user-mode core cycles per complete AVX2 product.
Each row compares LPMGen with the indicated baseline in a separate run.
\emph{Saved} is the median of seven paired percentages.}
\label{tab:avx2-official}
\begin{tabular}{@{}lllrrr@{}}
\toprule
Scheme & Backend & Compared with & LPMGen & Baseline & Saved\\
\midrule
ML-KEM & C & \texttt{pq-crystals} & 886 & 952 & $6.9\%$ \\
ML-DSA & C & \texttt{pq-crystals} & 2767.5 & 2933 & $5.6\%$ \\
\midrule
ML-KEM & Jasmin (fused) & \texttt{libjade} & 905 & 998 & $9.5\%$ \\
ML-DSA & Jasmin & \texttt{formosa-mldsa} & 3452 & 4336 & $20.4\%$ \\
\bottomrule
\end{tabular}
\end{table}

The generated C products used fewer cycles in all seven rounds for
ML-KEM~\cite{kyberavx2source} and ML-DSA~\cite{dilithiumavx2source}.
For ML-DSA, paired savings ranged from $2.6\%$ to $5.8\%$.
We retained the last two rounds, in which both implementations
exceeded $4500$ cycles.

\paragraph{Jasmin against Jasmin.}
We compiled both sets of AVX2 kernels with
\texttt{jasminc}~2026.03.2. Before timing, we checked each multiplier
against schoolbook multiplication on $300$ input pairs.
For ML-KEM we fused normalization into the first inverse NTT level
(\S\ref{sec:jasmin-fusion}).
The \texttt{libjade} baseline~\cite{libjade} copies both operands,
calls the ML-KEM-768 forward NTT on each copy, multiplies the resulting
quadratic leaves and applies the inverse NTT. We checked its output
modulo $q$ and timed it without an extra conversion to $[0,q)$.
For ML-DSA both implementations return canonical coefficients.
The \texttt{formosa-mldsa} baseline~\cite{formosamldsa} includes
operand copies, two forward NTTs, pointwise multiplication, the inverse
NTT, a conditional addition of $q$ and the output copy.

LPMGen used fewer cycles in all seven rounds for both schemes.
The paired savings ranged from $6.3\%$ to $10.8\%$ for ML-KEM
and from $19.9\%$ to $24.4\%$ for ML-DSA. The medians were $9.5\%$
and $20.4\%$, respectively. The C and Jasmin runs used different
baselines and do not measure the effect of switching backends.

\subsection{Comparison with Anthropic's FastPQ}
\label{sec:sampled}

We compare LPMGen with Anthropic's FastPQ~\cite{fastpq} at the
two forward NTT interfaces of \S\ref{sec:backward}.
Both implementations receive the same inputs and must meet the
same output order and coefficient bound. For ML-KEM, the timed
call starts with PRF output and includes sampling and the NTT,
returning coefficients in standard NTT order. For ML-DSA, the
call starts with signed coefficients in $[-4,4]$ and returns
coefficients in \emph{hat} order.
We compiled the generated C with both compilers in
\S\ref{sec:eval-setup} and linked the same FastPQ assembly
(\texttt{a9d52cd}) in each comparison.

\paragraph{ML-KEM.}
Starting after SHAKE, each call transforms 128 bytes of PRF output
into 256 coefficients at root $17$. We checked congruence against a
scalar transform and required both implementations to respect the
absolute bound of $14800$. FastPQ uses its published sequence of
three assembly routines on AVX2 and its combined entry on AVX-512.

\paragraph{ML-DSA.}
FastPQ's \texttt{ntt\_small} maps 256 signed bytes in $[-4,4]$ to
256 signed words in the order expected by its multiplier
(\emph{hat}). With $2^k$ lanes of 32 bits, this order exchanges
index bits $0$ and $k$, so starting the backward search in this
layout avoids an exchange after the final butterfly. We compared
the output with a scalar eight-level transform at root $1753$ in
the same order and required magnitude at most $8.2q$ for
$q=8380417$.
Both implementations receive a scratch argument, which the generated
code leaves unused. Timing excludes sampling and conversion to
standard order.

\begin{table}[!htbp]
\centering\small
\caption{Core cycles per call at Anthropic's FastPQ interfaces.
ML-KEM includes sampling and ML-DSA starts with small coefficients.
\emph{Layers} counts the initial NTT levels folded into input
preparation (\S\ref{sec:fold-input}). \emph{Saved} is the median of
seven paired percentages relative to FastPQ. A dagger marks an
unresolved comparison.}
\label{tab:replay-small}
\begin{tabular}{@{}lllrrrr@{}}
\toprule
Scheme & ISA & Compiler & Layers & LPMGen & FastPQ & Saved\\
\midrule
ML-KEM & AVX2 & GCC & 2 & 288 & 343 & $16.0\%$ \\
ML-KEM & AVX2 & Clang & 2 & 275 & 339 & $19.1\%$ \\
ML-KEM & AVX-512 & GCC & 2 & 245 & 245 & $0.0\%^{\dagger}$ \\
ML-KEM & AVX-512 & Clang & 2 & 256 & 245 & $-4.5\%^{\dagger}$ \\
\midrule
ML-DSA & AVX2 & GCC & 1 & 817 & 910 & $10.1\%$ \\
ML-DSA & AVX2 & Clang & 1 & 751 & 899 & $16.6\%$ \\
ML-DSA & AVX-512 & GCC & 2 & 476 & 508 & $6.3\%$ \\
ML-DSA & AVX-512 & Clang & 2 & 471 & 509 & $7.5\%$ \\
\bottomrule
\end{tabular}
\end{table}

\paragraph{Single-call results.}
LPMGen used fewer cycles in six of the eight comparisons
(\autoref{tab:replay-small}). The savings ranged from $10.1\%$ to
$19.1\%$ on AVX2 and from $6.3\%$ to $7.5\%$ for ML-DSA on AVX-512.

The two remaining comparisons were ML-KEM on AVX-512. With GCC the
medians were equal. With Clang the generated kernel used $4.5\%$
more cycles. Its smallest paired gap was ten cycles, the same as
the largest gap between the two FastPQ entries. Both differences
remain unresolved under the rule in \S\ref{sec:eval-setup}.

% sections/S-other.tex
\subsection{AVX2 multiplication across thirteen rings}
\label{sec:eval-breadth}

Alongside ML-KEM and ML-DSA, \autoref{tab:product-corpus} covers
HAETAE~\cite{haetae}, the Aigis schemes from
the 2018--2019 CACR competition~\cite{aigis}, NewHope~\cite{newhope},
HILA5~\cite{hila5}, LIMA~\cite{lima} and qTESLA~\cite{qtesla}.
NewHope and HILA5 share one ring.

We timed complete products with canonical outputs. The autotuner
selected the schedules for ML-KEM, ML-DSA and NewHope-1024.
The cost model selected the other ten.

\begin{table}[!htbp]
\centering\small
\caption{Median user-mode core cycles per AVX2 product.
An asterisk identifies a schedule selected by timing on the R750.
The shared NewHope/HILA5 ring counts once.}
\label{tab:product-corpus}
\begin{tabular}{lrrr}
\toprule
Parameter set & $n$ & $q$ & Cycles\\
\midrule

% sections/product-corpus.tex
ML-KEM$^{*}$ & 256 & 3329 & 886 \\
ML-DSA$^{*}$ & 256 & 8380417 & 2767.5 \\
HAETAE & 256 & 64513 & 2782 \\
Aigis-Enc$^{\ddagger}$ & 256 & 7681 & 1957 \\
Aigis-Sig-1$^{\ddagger}$ & 256 & 2021377 & 4599.5 \\
Aigis-Sig-2/3$^{\ddagger}$ & 256 & 3870721 & 4589 \\
NewHope-512 & 512 & 12289 & 2652.5 \\
NewHope/HILA5$^{*}$ & 1024 & 12289 & 5624 \\
LIMA-512 & 512 & 18433 & 6796.5 \\
LIMA-1024 & 1024 & 40961 & 14931 \\
LIMA-2048 & 2048 & 40961 & 32607 \\
qTESLA-p-I & 1024 & 343576577 & 18380 \\
qTESLA-p-III & 2048 & 856145921 & 56104.5 \\

\bottomrule
\end{tabular}
\par\smallskip
\begin{minipage}{.96\linewidth}\footnotesize
$^{\ddagger}$ Interpret these absolute counts with caution.
For each marked ring, the seven round medians span less than $1.6\%$
of their median. We retained all seven rounds. We could not verify
whether sibling CPU~82 was idle throughout these runs
(\S\ref{sec:eval-setup}).
\end{minipage}
\end{table}

\paragraph{HAETAE-2 on AVX2.}
The AVX2 code for HAETAE-2~\cite{kpqc,haetae} in SUPERCOP~20260627~\cite{supercop}
(\texttt{crypto\_sign/haetae2/avx2}) derives from the AVX2 code for ML-DSA and
uses $32$-bit lanes. We composed its forward transforms, pointwise
product and inverse. The inverse leaves $|c_i|<q$, so we included
a vector conditional addition of $q$ for canonical output.

LPMGen used $2782$ cycles versus $2824.5$ for SUPERCOP, saving $1.5\%$
(median paired). The minimum gap over seven rounds was $28.5$ cycles,
above the $4.5$-cycle threshold (\S\ref{sec:eval-setup}).

\newpage

% sections/S-ngcc.tex
\subsection{Comparison with NGCC submissions}
\label{sec:eval-ngcc}

LPMGen passed the product checks on all ten rings from seven
NGCC submissions~\cite{ngccround1}. Of eight baselines timed alongside LPMGen, six use AVX2 forward and
inverse NTTs and two mix scalar and vector code. All eight passed the
direction check (\S\ref{sec:eval-setup}).

\paragraph{Submissions' own pipelines.}
\autoref{tab:ngcc-pipeline} compares the generated multiplier with
the pipelines used by BiT and DARTS. Both perform two forward
transforms, a base multiplication and an inverse, with BiT inserting
a Montgomery lift before the inverse. LPMGen saved $3.0\%$ for
BiT-256 and $28.5\%$ for DARTS-128.

For BiT-128, LPMGen took $50.8\%$ more cycles than the submission.
The modulus $q=26881$ fits in a signed $16$-bit lane, but the first
sum in our inverse NTT and the additions in our base multiplication
require room for $2q=53762$ (\S\ref{sec:lazy}). LPMGen therefore uses
$32$-bit lanes and processes eight coefficients per AVX2 vector.
The submission uses $16$-bit lanes and processes sixteen.
The two pipelines also differ in their call boundaries and arithmetic
contracts, so this comparison cannot isolate the cost of wider lanes.

\begin{table}[htbp]
\centering\small
\caption{The submissions' own pipelines. Median user-mode core cycles per AVX2 product.
For each row, \emph{Saved} is the median of seven paired percentages
relative to the submission.}
\label{tab:ngcc-pipeline}
\begin{tabular}{@{}lrrrrr@{}}
\toprule
Scheme & $n$ & $q$ & LPMGen & Submission & Saved\\
\midrule

% sections/ngcc-own.tex
BiT-128$^{\ddagger}$ & 256 & 26881 & 4497 & 2978 & $-50.8\%$ \\
BiT-256 & 512 & 119297 & 6436 & 6633 & $3.0\%$ \\
DARTS-128 & 512 & 130817 & 6910 & 9757.5 & $28.5\%$ \\

\bottomrule
\end{tabular}
\par\smallskip
\begin{minipage}{.96\linewidth}\footnotesize
$^{\ddagger}$ The same caveat about sibling CPU~82 as in
\autoref{tab:product-corpus} applies to both BiT-128 timings.
LPMGen took more cycles than the submission in all seven rounds.
\end{minipage}
\end{table}

\paragraph{Matched complete products.}
\autoref{tab:ngcc-matched} compares five complete negacyclic products.
Against the three implementations with AVX2 forward and inverse NTTs,
LPMGen saved $32.2\%$ for BW-KEM C512, $42.0\%$ for Aigis-Enc+ and
$17.1\%$ for Aigis-Sig+. For Aigis-Enc+ $(1024,3329)$ we time both
layout conversions: its eight length-128 transforms require
coefficient $8k+r$ at offset $128r+k$.

\paragraph{Mixed scalar and vector code.}
Both OPSsig versions use AVX2 assembly for pointwise multiplication.
OPSsig-512's forward NTT multiplies eight lanes at once but applies scalar
Montgomery reduction per lane. OPSsig-1024 uses scalar C transform loops.
Savings of $89.5\%$ and $91.0\%$, respectively, include input copies, both
forward NTTs, pointwise multiplication and the inverse NTT.

\paragraph{Scalar reference.}
The COMPASS-SIG wrapper calls scalar transforms. LPMGen's AVX2 medians
were $2698$ cycles for $(256,2081281)$ and $6883$ for $(512,8380417)$.

\begin{table}[htbp]
\centering\small
\caption{Complete products with matched interfaces. Median user-mode
core cycles per product. The two OPSsig baselines mix scalar and vector code.
For each row, \emph{Saved} is the median of seven paired percentages
relative to the submission.}
\label{tab:ngcc-matched}
\begin{tabular}{@{}lrrrrr@{}}
\toprule
Scheme & $n$ & $q$ & LPMGen & Submission & Saved\\
\midrule

% sections/ngcc-replayed.tex
BW-KEM C512 & 512 & 3329 & 2241 & 3305 & $32.2\%$ \\
OPSsig-512 & 512 & 67104769 & 6909 & 65595 & $89.5\%$ \\
OPSsig-1024 & 1024 & 67104769 & 15529 & 172458 & $91.0\%$ \\
Aigis-Enc+ & 1024 & 3329 & 6493 & 11203.5 & $42.0\%$ \\
Aigis-Sig+ & 512 & 4171777 & 6702 & 8067 & $17.1\%$ \\

\bottomrule
\end{tabular}
\end{table}

% sections/S-saber.tex
\subsection{Comparison with Saber implementations}
\label{sec:saber-comparison}

We used the ring of Saber~\cite{saber} with $n=256$, $q=8192$,
one centered operand and the other in $[-5,5]$.
LPMGen uses the bound on the second operand to reconstruct the
product from residues modulo $7681$ and $10753$ (\S\ref{sec:crt}).
We compared the fused AVX2 implementation with KU Leuven COSIC's
AVX2 Toom--Cook implementation for Saber~\cite{saberimpl} and the
multi-modulus NTT of Chung et al.~\cite{chung2021nttunfriendly}.
All three implementations received identical inputs. The Toom--Cook
adapter initializes one padding slot to zero before its first read.

We used the single-call protocol of \S\ref{sec:eval-setup}. We
timed one complete multiplication, including conversion to the
auxiliary primes and reconstruction.

\begin{table}[htbp]
\centering\small
\caption{Saber on AVX2. Median user-mode core cycles per product.
\emph{Saved} is the median of seven paired percentages relative to
Toom--Cook. The dagger marks the only unresolved comparison in this
column (\S\ref{sec:eval-setup}).}
\label{tab:paired-saber}
\begin{tabular}{@{}lrrrr@{}}
\toprule
Compiler & LPMGen & Toom--Cook & Chung et al. & Saved\\
\midrule
GCC & 2107 & 2094 & 1947 & $-0.6\%^{\dagger}$ \\
Clang & 1796 & 2482.5 & 1935 & $27.7\%$ \\
\bottomrule
\end{tabular}
\end{table}

With GCC the generated product took $13$ cycles more than Toom--Cook
(\autoref{tab:paired-saber}). The smallest paired gap was eight
cycles, below the $12.5$-cycle variation between the two Toom--Cook
entries. With Clang the smallest gap was $346$ cycles, above the
$1.5$-cycle threshold. We duplicated only Toom--Cook, so the
direction check applies only to that baseline. Relative to the
multi-modulus NTT, LPMGen used $8.2\%$ more cycles with GCC and
$7.1\%$ fewer with Clang in paired rounds.

The Toom--Cook code uses AVX2 intrinsics in C. With the same source
and flags, its median rose by $18.6\%$ from GCC to Clang, while
LPMGen's fell by $14.8\%$. Both changes contributed to the
$27.7\%$ saving with Clang.

% sections/11-conclusion.tex
\section{Conclusion}
\label{sec:conclusion}

We presented LPMGen, a code generator for vectorized NTT-based
polynomial multiplication on AVX2 and AVX-512. LPMGen jointly selects
coefficient layouts and modular reductions for the two forward NTTs,
the multiplication in the NTT domain and the inverse NTT. A permutation
eliminated from a forward NTT can reappear in the leaf product or the
inverse NTT. To account for this cost, the autotuner compiles shortlisted
schedules and times complete products on the target processor.
For forward NTTs with a prescribed output layout, LPMGen searches
backwards from that layout to fold one or two butterfly levels into
the preparation of small inputs.

The generated AVX2 multipliers passed differential tests for all $23$
dimension--modulus pairs. For ML-KEM and ML-DSA, the generated C code
used $6.9\%$ and $5.6\%$ fewer cycles per product, respectively, than
\texttt{pq-crystals} AVX2 assembly. The AVX2 Jasmin code saved $9.5\%$
against \texttt{libjade} for ML-KEM and $20.4\%$ against
\texttt{formosa-mldsa} for ML-DSA. At Anthropic's FastPQ interfaces,
the generated AVX2 forward NTTs saved $10.1\%$--$19.1\%$.

For BiT-128, LPMGen used $50.8\%$ more cycles than the submitted AVX2
pipeline. The two implementations differ in lane width ($32$ versus
$16$ bits) and arithmetic contracts (\S\ref{sec:eval-ngcc}).
For Saber, the same generated AVX2 code used $7.1\%$ fewer cycles than
the multi-modulus NTT with Clang and $8.2\%$ more with GCC.

\paragraph{Future work.}
We plan to use per-lane bounds to choose where to reduce coefficients
and where to widen them. For BiT-128, we will test whether centering
coefficients before additions lets us retain $16$-bit lanes long enough
to offset the cost of extra reductions and conversions.
We also plan to use compiler output to account for spills, reloads
and instruction scheduling in the cost model. We will measure how
many candidates the autotuner must compile and time to reach a given
single-call latency on each target processor.

\paragraph{Use of AI tools.}
OpenAI Codex assisted with implementation, benchmark scripts,
analysis of experimental results and manuscript revision.

\newcommand{\etalchar}[1]{$^{#1}$}

\end{document}